\documentclass[onecolumn,american]{IEEEtran}
\usepackage[T1]{fontenc}
\usepackage[utf8]{inputenc}
\usepackage{amsmath}
\usepackage{amsthm}
\usepackage{amssymb}
\usepackage{graphicx}

\makeatletter
\theoremstyle{plain}
\newtheorem{thm}{\protect\theoremname}
\theoremstyle{remark}
\newtheorem{rem}[thm]{\protect\remarkname}
\theoremstyle{definition}
\newtheorem{defn}[thm]{\protect\definitionname}
\theoremstyle{plain}
\newtheorem{prop}[thm]{\protect\propositionname}
\theoremstyle{plain}
\newtheorem{cor}[thm]{\protect\corollaryname}

\makeatother

\usepackage{babel}
\providecommand{\corollaryname}{Corollary}
\providecommand{\definitionname}{Definition}
\providecommand{\propositionname}{Proposition}
\providecommand{\remarkname}{Remark}
\providecommand{\theoremname}{Theorem}

\begin{document}
\title{Poisson Pulse Network: A Multi-User Poisson Channel with a Continuum of Nodes}
\author{Cheuk Ting Li\\
Department of Information Engineering, The Chinese University of Hong Kong, Hong Kong, China\\
Email: ctli@ie.cuhk.edu.hk}
\maketitle
\begin{abstract}
We introduce a large-scale multi-user Poisson channel, called Poisson pulse network (PPN), where every point in a Euclidean space can be a node capable of emitting pulses according to a Poisson process and detecting them. A pulse propagates like a sphere with radius increasing with time, which models the scenarios in underwater acoustic networks, molecular communication, and information propagation in a crowd. Unlike prior works on scaling limits of networks with a growing number of nodes, PPN can have a number of nodes that is exactly the size of the continuum, and can also encompass finite-node networks. This is accomplished by considering a general node power measure which can be continuous or discrete. We exactly characterize the capacity region of the uniform PPN where the node power measure is a multiple of the Lebesgue measure. We also characterize the capacity when there is one message, with countably many transmitter nodes and finitely many receiver nodes.
\end{abstract}


\section{Introduction}

Motivated by the increasing number of communicating devices, there is a growing interest in networks with a large number of nodes, such as large-scale molecular communication nanonetworks \cite{deng2017analyzing,dissanayake2019interference,sabu2019analysis}, underwater acoustic networks \cite{lucani2008capacity,shin2010capacity}, wireless ad hoc networks \cite{gupta2000capacity,xie2004network,ozgur2007hierarchical,niesen2009capacity}, random access networks \cite{chen2017capacity,villacres2026fundamental}, and communication over infinite spatial random graphs \cite{komjathy2021penalising}. 

We propose a communication network called \emph{Poisson pulse network (PPN)}, which is a generalization of the Poisson channel \cite{kabanov1978capacity,davis1980capacity,wyner1988capacity,shamai1990capacity} (with only peak power constraint, without dark current).\footnote{For simplicity, we only consider peak power constraint, and do not consider dark current. Extensions to also include dark current and average power constraint are discussed in Section \ref{sec:extensions}, but are not the focus of this paper.} Each point in $\mathbb{R}^{2}$ (or more generally $\mathbb{R}^{d}$) can be a node, and each node is capable of emitting a pulse which propagates as a circle (or more generally, a sphere) centered at the transmitter, with radius growing linearly with time. Each node observes the pulses sent by other nodes as they arrive at the node (it only knows the arrival time of the pulse, not its source or amplitude), and decides whether to attempt emitting a pulse based on its current information. Each node has an arbitrary subset of messages and demand an arbitrary subset of messages, similar to network coding \cite{ahlswede2000network,li2003linear}. Hence, our setting can model a certain version of the Poisson multiple-access channel \cite{lapidoth2002poisson}, interference channel \cite{lai2015capacity} and broadcast channel \cite{lapidoth2003wide,hyeji2016superposition}.

Unlike previous works on scaling limits of networks over the Euclidean space where the number of nodes is finite and approaches infinity (or is at most countably infinite) \cite{gupta2000capacity,xie2004network,ozgur2007hierarchical,niesen2009capacity,lucani2008capacity}, the number of nodes in PPN can be \emph{exactly infinite} and the size of the continuum, in the sense that each point in $\mathbb{R}^{d}$ is a node that operates separately. For networks with densely distributed nodes such as molecular communication with nano-machines \cite{deng2017analyzing,dissanayake2019interference,sabu2019analysis}, PPN is a simple and natural scale-invariant infinitesimal model, similar to how we often model fluid as a continuum rather than a finite collection of molecules.

More generally, we consider the \emph{node power measure} $\rho$, which is a measure over $\mathbb{R}^{d}$. If $\rho$ is a discrete measure, then we have discrete nodes. If $\rho$ is a continuous measure, we have a continuum of nodes. Hence, our setting naturally encompasses both the discrete-node and the continuous-node settings, in a similar spirit as how general probability measures naturally encompass discrete and continuous distributions. See Remark \ref{rem:why} for further justifications. 

\begin{figure}
\begin{centering}
\includegraphics[scale=0.75]{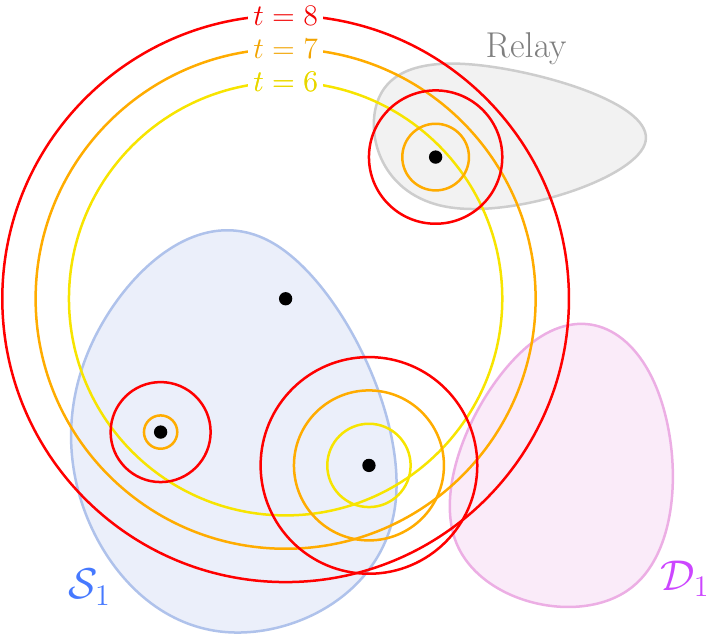}
\par\end{centering}
\caption{A PPN over $\mathbb{R}^{2}$, with nodes in the source set $\mathcal{S}_{1}$ trying to send a message to nodes in the destination set $\mathcal{D}_{1}$. There are $3$ nodes in $\mathcal{S}_{1}$ (the black dots) that successfully emitted pulses. The pulses travel as circles with radius increasing with time $t$. Each node in a relay region attempts to repeat the pulses it receives, and there is one relay node that successfully emitted a pulse upon detecting a pulse earlier.}\label{fig:ppn_intro}

\end{figure}

If the nodes can precisely control the time of a pulse, then they can use the time to encode a real number, allowing infinite communication rate. Hence, we only allow approximate control of the timing. If a node attempts to emit a pulse during a time interval, then pulses will be emitted during that interval according to a Poisson process. Therefore, our setting is a generalization of the Poisson channel with peak power constraint (and perfect feedback) \cite{kabanov1978capacity,davis1980capacity,wyner1988capacity,shamai1990capacity}. Refer to Figure \ref{fig:ppn_intro} for an illustration.

The main result in this paper is that, in a uniform PPN where the transmission power is uniform over $\mathbb{R}^{d}$ (the node power measure $\rho$ is a multiple of the Lebesgue measure), the capacity region coincides with the cut-set outer bound (Theorem \ref{thm:enough_infinite}). Multiple disjoint transmitter regions can broadcast their messages over an arbitrary region simultaneously at the maximum rate. There is no penalty due to interference between transmitters. This is achieved by utilizing other nodes in $\mathbb{R}^{d}$ as relays. This is in stark contrast to the Poisson multiple-access channel \cite{lapidoth2002poisson} and interference channel \cite{lai2015capacity}, where interference decreases capacity. 

We also characterize the capacity for general $\rho$ when there is only one message under certain conditions, for example, when there are only countably many transmitter nodes and finitely many receiver nodes (Theorem \ref{thm:single}), though completely characterizing the capacity for infinitely many nodes appears to be difficult. There is a fundamental difference between having a finite but unbounded number of nodes, and having a continuum of nodes.

\smallskip{}

\subsection{Potential Applications}

The Poisson pulse network can serve as a simple model of real-world communication settings with finite propagation speed and possibly a large number of nodes:

\smallskip{}

\paragraph*{Acoustic communication}

Consider an underwater acoustic communication setting \cite{bjorno2017applied}, where several pulse transmitters (which can emit cylindrical waves) attempt to communicate with several receivers. If a transmitter at the origin $\mathbf{0}\in\mathbb{R}^{2}$ emits a pulse at time $0$, the pressure at location $\mathbf{v}\in\mathbb{R}^{2}$ at time $t$ is proportional to \cite[eqn. 2.74]{buckingham2017sound}
\begin{equation}
\frac{1}{\sqrt{t^{2}-\Vert\mathbf{v}\Vert^{2}}}\Big(\delta(t-\Vert\mathbf{v}\Vert)-\frac{t\mathbf{1}\{t\ge\Vert\mathbf{v}\Vert\}}{t^{2}-\Vert\mathbf{v}\Vert^{2}}\Big),\label{eq:acoustic}
\end{equation}
where $\delta$ is the delta function, and we assume that the phase speed of the acoustic waves is $1$. Hence, if a receiver at $\mathbf{v}$ uses a detector which detects whether the pressure is above a certain threshold, it will likely only detect the ``impulse'' component $\delta(t-\Vert\mathbf{v}\Vert)$, which is infinitely stronger than the continuous ``wake'' component $t\mathbf{1}\{t\ge\Vert\mathbf{v}\Vert\}\cdots$. The impulse component has a circular wavefront $\{\mathbf{v}:\Vert\mathbf{v}\Vert=t\}$, which justifies the assumption of the PPN. A PPN with a continuum of nodes can be regarded as an acoustic communication network with transmitter and receiver arrays spanning an area (similar to electromagnetic information theory \cite{wan2023mutual,zhu2024electromagnetic}). It can also be regarded as a large-scale underwater network \cite{lucani2008capacity,shin2010capacity}, where the number of transmitters and receivers is large enough that it is accurate to model them as a continuum.

\smallskip{}

\paragraph*{Molecular communication}

In molecular communication networks \cite{deng2017analyzing,dissanayake2019interference,sabu2019analysis,farsad2018communication,aminian2015capacity,etemadi2019capacity}, transmitters release molecules, which propagate through diffusion to receivers after a certain delay. Existing works often assume that the molecules travel according to Brownian motion \cite{deng2017analyzing,dissanayake2019interference,sabu2019analysis}, so the density follows the heat equation with an infinite speed of propagation. If we instead choose a model with a finite speed of propagation (which may be more realistic in some scenarios), we may use the porous medium equation \cite{vazquez2006porous} where, for a pulse emitted at $\mathbf{0}\in\mathbb{R}^{d}$ at time $0$, its concentration profile at location $\mathbf{v}\in\mathbb{R}^{d}$ at time $t>0$ is \cite{vazquez2006porous}
\begin{equation}
t^{-\alpha}\big(\max\{C-k\Vert\mathbf{v}\Vert^{2}t^{-2\beta},0\}\big)^{\frac{1}{m-1}},\label{eq:porous}
\end{equation}
where $\beta=1/(d(m-1)+2)$ is the spreading exponent, $m>1$ is the porous medium exponent, and $k,\alpha$ are some constants ($C>0$ is any constant). The profile has a spherical boundary growing with $t$, justifying the assumption of PPN (assuming the availability of threshold detectors with high sensitivity that can detect slight jumps in the concentration).\footnote{In PPN, we usually consider the radius of the boundary to grow linearly with time. For the porous medium equation, the radius grows like $t^{1/\beta}$ instead. This will be considered in Section \ref{subsec:exponent}.} Another possible model is random flight with a finite velocity bound (e.g., \cite{kolesnik2005planar}), where the concentration profile has a boundary that is a sphere with radius growing linearly in time. A nanonetwork contains a large number of transmitters and/or receivers which are nano-machines \cite{deng2017analyzing,dissanayake2019interference,sabu2019analysis,farsad2018communication,aminian2015capacity,etemadi2019capacity}. Unlike these prior works which focus on a large number of randomly located nodes, a PPN may contain a continuum of nodes, which is a theoretically simple limiting scenario of a massive nanonetwork.

\smallskip{}

\paragraph*{Propagating waves in a crowd}

Consider a dense crowd of individuals, such as the human audience in a stadium performing the wave \cite{farkas2002mexican}, swarm of bees \cite{kastberger2008social}, flock of birds \cite{procaccini2011propagating,vanni2011criticality} and school of fish \cite{doran2022fish,crosato2018informative}. We study a simplified non-rigorous communication model. Each individual is either in an excited state or a neutral state. For each individual, if enough of its neighbor are excited, then it becomes excited after a small delay for a short duration. Some individuals (the transmitters) are capable of spontaneously becoming excited. A group of transmitters in an area may be able to, but is not guaranteed to, start a cascading spread of excitement (a \emph{wave}). The starting times of these waves approximately form a Poisson process, and each wave propagates like a ball of growing radius. The transmitters can therefore transmit information through the crowd via controlling their excitement (e.g., animals may use such waves to signal the presence of predators \cite{kastberger2008social,procaccini2011propagating}). Loosely speaking, PPN can be regarded as a scaling limit of this model as the density of the crowd approaches infinity. 

\smallskip{}

\begin{rem}
\label{rem:why}By considering the node distribution as a general measure, the setting in this paper encompasses the case with finitely many nodes and the case with a continuum of nodes. One may raise the question whether this generality is desirable, or can we simply focus on the finite node setting and its scaling laws as the number of nodes approaches infinity, similar to \cite{gupta2000capacity,xie2004network,ozgur2007hierarchical,niesen2009capacity}.

The main reasons for considering a continuous-node model instead of a discrete-node model are theoretical simplicity and elegance. The parameters of a PPN (Definition \ref{def:finite_PPN}) are the node power measure, source and destination sets. Coding results on PPN depend on these parameters in a relatively simple manner. In comparison, a discrete-node model requires many parameters, such as the locations and characteristics of the discrete nodes (are they located according to a lattice or a random point process, and do they have the same power or random power). The coding results will likely depend on these parameters in a complicated manner, and it is difficult to justify why one formulation (e.g., whether we use lattice or point process, and the distribution of node power) is more natural than another. This is similar to the reason why studies on continuous-time channels (e.g., AWGN and Poisson channel) are valuable, and are not considered less important than their discrete-time counterparts.

We also emphasize that this paper is a theoretical contribution that proposes a simple network with a continuum of nodes with simple characterizations of the capacity region under some conditions. While PPN can be interpreted as a simplified model for acoustic and molecular communication, it is not meant to be accurate to reality, and should only be used as a ``first-order approximation'' that is theoretically tractable. There are other more accurate models, though they are often more complicated and less likely to admit elegant capacity results.
\end{rem}
\smallskip{}

\subsection{Related Works}

Bounds on the capacity of the discrete-time Poisson channel has been studied in \cite{shamai1990capacity,lapidoth2009capacity,cheraghchi2019improved}.  For a Poisson pulse network where there are relay nodes that are only allowed to repeat their received pulses, this can be approximately considered to be a Poisson channel with memory. Various models of Poisson channels with memory have been studied in \cite{aminian2015capacity,etemadi2019capacity}. A Poisson channel with infinitely many bands (but only two nodes) was studied in \cite{li2026onecold}.

In electromagnetic information theory \cite{wan2023mutual,zhu2024electromagnetic}, the communication between two continuous regions through an electromagnetic field is studied. It is similar to the setting in this paper in the sense that the transmitters and receivers occupy continuous regions, but different in the sense that \cite{wan2023mutual,zhu2024electromagnetic} did not consider a continuum of transceivers (but only finitely many transceivers with continuous regions). Also, we consider pulses forming a Poisson process instead of using electromagnetic waves, so our setting is a generalization of Poisson channels instead of the AWGN channel in \cite{wan2023mutual,zhu2024electromagnetic}.

There has been studies on how information propagates in a human crowd \cite{gallup2012visual,rio2018local} and a swarm of animals \cite{vanni2011criticality,wang2012quantifying,crosato2018informative}, though these studies focus on empirical properties of real-world crowds, not on mathematical communication models where coding theorems can be proved.

\smallskip{}

\subsection{Notations}\label{subsec:notations}

Entropy is in nats, and logarithms are natural logarithms. The set of nonnegative integers is $\mathbb{N}:=\{0,1,\ldots\}$. Write $[a:b]:=\{\lceil a\rceil,\ldots,\lfloor b\rfloor\}$, $[n]:=\{1,\ldots,\lfloor n\rfloor\}$. Given a statement $s$, its indicator function is $\mathbf{1}\{s\}$, which is $1$ if $s$ holds, or $0$ otherwise. The space of nondecreasing c\`{a}dl\`{a}g functions $\eta:[0,T]\to\mathbb{N}$ is denoted as $\mathbb{D}(T)$ (equipped with the Skorokhod topology and the Borel $\sigma$-algebra).  Given a measure $\mu$ over a space $\mathcal{S}$, and a subspace $\mathcal{T}\subseteq\mathcal{S}$, the restriction is denoted as $\mu|_{\mathcal{T}}(A):=\mu(A\cap\mathcal{T})$. The Dirac delta measure at $v\in\mathcal{S}$ is denoted as $\delta_{v}(A):=\mathbf{1}\{v\in A\}$. The Lebesgue measure (over $\mathbb{R}$ or $\mathbb{R}^{d}$) is denoted as $\lambda$. For a measure $\mu$ over a space $\mathcal{S}$ and a function $f:\mathcal{S}\to[0,\infty)$, write $f\mu$ for the measure $A\mapsto\int_{A}f(x)\mu(\mathrm{d}x)$, and $|\mu|:=\mu(\mathcal{S})$.

The unit closed ball in $\mathbb{R}^{d}$ is $\mathrm{B}^{d}:=\{\mathbf{x}\in\mathbb{R}^{d}:\Vert\mathbf{x}\Vert\le1\}$. The unit sphere is $\mathrm{S}^{d-1}:=\{\mathbf{x}\in\mathbb{R}^{d}:\Vert\mathbf{x}\Vert=1\}$. For sets $\mathcal{S}_{1},\mathcal{S}_{2}\subseteq\mathbb{R}^{d}$, write $\alpha\mathcal{S}_{1}:=\{\alpha\mathbf{x}:\mathbf{x}\in\mathcal{S}_{1}\}$, $\mathcal{S}_{1}+\mathcal{S}_{2}:=\{\mathbf{x}_{1}+\mathbf{x}_{2}:\mathbf{x}_{1}\in\mathcal{S}_{1},\mathbf{x}_{2}\in\mathcal{S}_{2}\}$, $\mathcal{S}_{1}-\mathcal{S}_{2}:=\{\mathbf{x}_{1}-\mathbf{x}_{2}:\mathbf{x}_{1}\in\mathcal{S}_{1},\mathbf{x}_{2}\in\mathcal{S}_{2}\}$.

Footnotes marked with ``(Technical remark)'' are details of the mathematical definitions, and are not required for intuitive understanding.

\smallskip{}

\section{Poisson Pulse Network}

We now define the network studied in this paper.
\begin{defn}
\label{def:finite_PPN}A \emph{finite-power Poisson pulse network (PPN)} is characterized by a tuple $(\rho,(\mathcal{S}_{i},\mathcal{D}_{i})_{i\in[\ell]})$, where:
\begin{itemize}
\item (Node power measure) $\rho$ is a finite measure over $\mathbb{R}^{d}$ (with the Borel $\sigma$-algebra) which describes the power of the nodes over $\mathbb{R}^{d}$. The total power available to nodes in $\mathcal{A}\subseteq\mathbb{R}^{d}$ is $\rho(\mathcal{A})$. Note that $\rho$ being finite means $\rho(\mathbb{R}^{d})<\infty$ (it does not mean that the support of $\rho$ is a finite set). Refer to Definition \ref{def:gen_PPN} for the general case where $\rho$ may be infinite. 
\item (Source sets) $\mathcal{S}_{i}\subseteq\mathbb{R}^{d}$ (a nonempty compact\footnote{A set $\mathcal{S}\subseteq\mathbb{R}^{d}$ is compact if and only if it is closed and bounded (Heine-Borel theorem).} set) is the set of nodes which can access the $i$-th message, for $i\in[\ell]$ (where $\ell$ is the number of messages).
\item (Destination sets) $\mathcal{D}_{i}\subseteq\mathbb{R}^{d}\backslash\mathcal{S}_{i}$ (a nonempty compact set) is the set of nodes which must decode the $i$-th message.
\end{itemize}
\end{defn}
\smallskip{}

Refer to Figure \ref{fig:ppn_intro} for an illustration. A coding scheme for a PPN is defined as follows.

\begin{figure}
\begin{centering}
\includegraphics[scale=0.8]{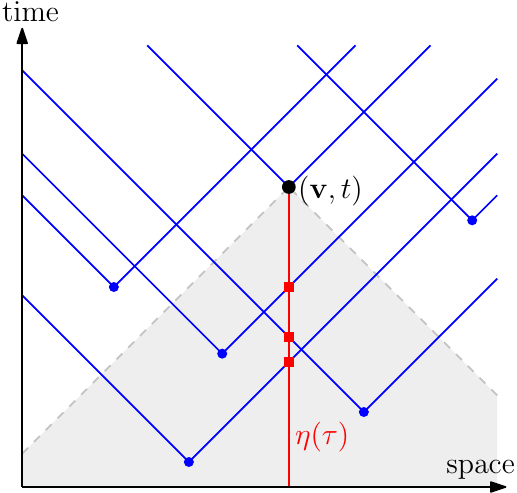}
\par\end{centering}
\caption{A PPN with $d=1$ dimension, where each blue dot is a space-time point where a pulse was emitted at that position at that time. Those pulses propagate as two diagonal lines in the space-time graph (the light cone). We consider a node $\mathbf{v}$ at time $t$, which observes $\eta(\tau)$ for $\tau\in[0,t)$ containing information of the arrival times of past pulses arriving at $\mathbf{v}$ (the red square dots on the red line), and has to decide whether to attempt to emit pulses. Node $\mathbf{v}$ at time $t$ can only observe pulses originating from the past light cone (gray region).}\label{fig:ppn_def}
\end{figure}

\smallskip{}

\begin{defn}
A \emph{coding scheme} for a finite-power PPN with time duration $T>0$ and rate tuple $(R_{i})_{i\in[\ell]}$ ($R_{i}\ge0$ is the rate of the $i$-th message) is a pair of measurable encoding and decoding functions $(f,g)$, 
\begin{align*}
f:\, & \mathbb{R}^{d}\times[0,T]\times\mathbb{D}(T)\times\mathcal{M}\to[0,1],\\
g:\, & \mathbb{R}^{d}\times\mathbb{D}(T)\times\mathcal{M}\to\mathcal{M},
\end{align*}
where $\mathcal{M}:=\prod_{i=1}^{\ell}[e^{TR_{i}}]$ is the space of all messages. Intuitively, $f(\mathbf{v},t,\eta,\mathbf{m})$ is the intensity of the transmitter at node $\mathbf{v}$ at time $t$ if the \emph{detection history} at the node is $\eta$ (i.e., $\eta:[0,T]\to\mathbb{N}$ where $\eta(\tau)$ is the number of pulses that arrived at node $\mathbf{v}$ during time $[0,\tau]\cap[0,t)$; see Section \ref{subsec:notations} for the definition of $\mathbb{D}(T)$), and the messages are $\mathbf{m}=(m_{i})_{i\in[\ell]}$. Also, $g(\mathbf{v},\eta,\mathbf{m})$ is the decoded messages by node $\mathbf{v}$ if the detection history at time $T$ is $\eta$ and the messages are $\mathbf{m}$. The value of $f$ controls how likely a pulse is emitted by $\mathbf{v}$ at time $t$. We impose the requirements:
\begin{itemize}
\item The values of $f(\mathbf{v},t,\eta,\mathbf{m})$ and $g(\mathbf{v},\eta,\mathbf{m})$ do not depend on $m_{i}$ if $\mathbf{v}\notin\mathcal{S}_{i}$, since node $\mathbf{v}$ cannot access message $m_{i}$.
\item The value of $f(\mathbf{v},t,\eta,\mathbf{m})$ does not depend on $\eta(\tau)$ for $\tau\ge t$,\footnote{This means $f(\mathbf{v},t,\eta,\mathbf{m})=f(\mathbf{v},t,\tilde{\eta},\mathbf{m})$ as long as $\eta(\tau)=\tilde{\eta}(\tau)$ for every $\tau\in[0,t)$.} since node $\mathbf{v}$ can only know past arrivals. Hence, we sometimes use $f(\mathbf{v},t,\eta,\mathbf{m})$ on $\eta(\tau)$ only defined over $\tau\in[0,t)$, which technically refers to $f(\mathbf{v},t,\bar{\eta},\mathbf{m})$ with $\bar{\eta}(\tau):=\eta(\tau)$ for $\tau<t$, and $\bar{\eta}(\tau):=\lim_{\tau'\uparrow t}\eta(\tau')$ for $\tau\ge t$. 
\end{itemize}
\end{defn}
\smallskip{}

We finally define how the pulses are generated by the coding scheme. The definitions are quite technical. Intuitive explanations will be given in Section \ref{subsec:explanations}.

\smallskip{}

\begin{defn}
Given a finite-power PPN and a coding scheme, they induce a random message tuple $\mathbf{M}=(M_{i})_{i\in[\ell]}\sim\mathrm{Unif}(\mathcal{M})$ and a regular marked point process $N$ over $\mathbb{R}^{d}\times[0,T]$ \cite{daley2003introduction},\footnote{(Technical remark) A regular marked point process over $\mathbb{R}^{d}\times[0,T]$ with reference measure $\rho$  is a point process whose probability measure is absolutely continuous with respect to the marked Poisson process generated by first generating a Poisson process over $[0,T]$ with rate $1$, and then attaching i.i.d. marks following the distribution $\rho$ (normalized to a probability measure) to each point \cite[Prop. 7.3.I]{daley2003introduction}.}  called the \emph{pulse process}. $N$ is a random $\mathbb{N}$-valued measure over $\mathbb{R}^{d}\times[0,T]$ \cite{daley2003introduction,last2017lectures}, where $N(\mathcal{A}\times[t_{0},t_{1}])$ (for $\mathcal{A}\subseteq\mathbb{R}^{d}$) is the number of pulses emitted within $\mathcal{A}$ during time $t\in[t_{0},t_{1}]$.  The conditional intensity measure \cite{daley2003introduction}\footnote{(Technical remark) The conditional intensity function \cite[Def. 7.3.II]{daley2003introduction} of $N$ with respect to the reference measure $\rho$  is $\mu_{t}(\mathbf{v})$.} of $N$ at time $t$ given the past $N|_{\mathbb{R}^{d}\times[0,t)}$ and $\mathbf{M}$ is the measure $\mu_{t}\rho$ (recall that $(\mu_{t}\rho)(A):=\int_{A}\mu_{t}(\mathbf{v})\rho(\mathrm{d}\mathbf{v})$), where the conditional intensity function is $\mu_{t}:\mathbb{R}^{d}\to[0,1]$,
\begin{equation}
\mu_{t}(\mathbf{v}):=f\big(\mathbf{v},t,\,\big([0,t)\ni\tau\mapsto N((\mathbf{v},\tau)-\mathcal{C})\big),\,\mathbf{M}\big),\label{eq:mu_t}
\end{equation}
where $\mathcal{C}:=\{(\mathbf{w},\tau)\in\mathbb{R}^{d}\times\mathbb{R}:\,\Vert\mathbf{w}\Vert\le\tau\}$ is the \emph{light cone}. Note that $(\mathbf{v},\tau)-\mathcal{C}=\{(\mathbf{w},\tau')\in\mathbb{R}^{d}\times\mathbb{R}:\,\Vert\mathbf{w}-\mathbf{v}\Vert\le\tau-\tau'\}$ is the \emph{past light cone} at space-time $(\mathbf{v},\tau)$. If $(\mathbf{w},\tau')\in(\mathbf{v},\tau)-\mathcal{C}$, then a pulse emitted by $\mathbf{w}$ at time $\tau'$ would arrive at $\mathbf{v}$ at or before time $\tau$.\footnote{Instead of having the pulse spread like a ball with radius proportional to the elapsed time $t$, we can also have the radius proportional to $t^{\beta}$ like the porous medium equation \cite{vazquez2006porous}. This is discussed in Section \ref{subsec:exponent}.} The function $[0,t)\ni\tau\mapsto N((\mathbf{v},\tau)-\mathcal{C})$ maps $\tau\in[0,t)$ to the number of pulses that have arrived at node $\mathbf{v}$ by time $\tau$. Equation (\ref{eq:mu_t}) means that the conditional expected number of pulses emitted in $\mathcal{A}\subseteq\mathbb{R}^{d}$ during time $[t,t+\mathrm{d}t)$, given the past $(N|_{\mathbb{R}^{d}\times[0,t)},\mathbf{M})$, is (using the notation in \cite[eqn. (7.2.3')]{daley2003introduction}) 
\begin{align*}
 & \mathbb{E}\Big[N(\mathcal{A}\times[t,t+\mathrm{d}t))\,\Big|\,N|_{\mathbb{R}^{d}\times[0,t)},\mathbf{M}\Big]\\
 & =\Big(\int_{A}\mu_{t}(\mathbf{v})\rho(\mathrm{d}\mathbf{v})\Big)\mathrm{d}t.
\end{align*}
Refer to Figure \ref{fig:ppn_def} for an illustration. An error occurs if there exist $i\in[\ell]$ and $\mathbf{v}\in\mathcal{D}_{i}$ such that
\begin{equation}
g_{i}(\mathbf{v},(\tau\mapsto N((\mathbf{v},\tau)-\mathcal{C})),\mathbf{M})\neq M_{i},\label{eq:decoding}
\end{equation}
where $g_{i}(\cdots)$ is the $i$-th component of $g(\cdots)$. The error probability is the probability of this error event.   The rate tuple $(R_{i})_{i}$ is \emph{achievable} if for every $\epsilon>0$ and minimum time duration $T_{0}>0$, there exists a coding scheme with time duration at least $T_{0}$ which has error probability at most $\epsilon$. The \emph{capacity region} of the PPN is the closure of the set of achievable rate tuples. If there is only $\ell=1$ message, the \emph{capacity} is the supremum of achievable rates $R_{1}$.
\end{defn}
\smallskip{}

We now give a general definition of PPN where $\rho$ can be infinite, i.e., the total power available to nodes may be unlimited. A coding scheme in this case would first need to choose a finite node power measure $\tilde{\rho}\le\rho$, and limit the power usage to $\tilde{\rho}$. Hence, the total power in this case is unlimited in the sense that the coding scheme can use an arbitrarily large (but finite) $\tilde{\rho}$, but the total power is not actually infinite.\footnote{An actual infinite transmission power may cause the number of pulses arriving at a node to be infinite, which would not fit the definition of $\eta\in\mathbb{D}(T)$.} Throughout this paper, PPN refers to the following general PPN, not the finite-power PPN.

\smallskip{}

\begin{defn}
\label{def:gen_PPN}A \emph{(general) Poisson pulse network (PPN)} is characterized by a tuple $(\rho,(\mathcal{S}_{i},\mathcal{D}_{i})_{i\in[\ell]})$, where $\rho$ is a (finite or infinite) measure over $\mathbb{R}^{d}$, and $\mathcal{S}_{i},\mathcal{D}_{i}$ are defined as in Definition \ref{def:finite_PPN}. A \emph{coding scheme} for the general PPN is a tuple $(\tilde{\rho},f,g)$ where $\tilde{\rho}$ is a finite measure over $\mathbb{R}^{d}$ with $\tilde{\rho}\le\rho$ (i.e., $\tilde{\rho}(\mathcal{A})\le\rho(\mathcal{A})$ for all $\mathcal{A}$), and $(f,g)$ is a coding scheme for the finite-power PPN $(\tilde{\rho},(\mathcal{S}_{i},\mathcal{D}_{i})_{i\in[\ell]})$. The capacity region is defined in the same manner as finite-power PPN.
\end{defn}
\smallskip{}

One interesting special case is \emph{uniform PPN} with power density $\gamma>0$, where $\rho$ is the uniform measure with magnitude $\gamma$, i.e., $\rho(\mathcal{A})=\gamma\lambda(\mathcal{A})$ where $\lambda$ is the Lebesgue measure. This correspond to a uniformly distributed crowd (see the introduction).

\smallskip{}

\subsection{Intuitive Explanations}\label{subsec:explanations}

We now explain the definitions. The encoding function $f$ controls the transmission intensity of the nodes. If $f(\mathbf{v},t,\eta,\mathbf{m})=1$ for all $\mathbf{v},t,\eta,\mathbf{m}$, this means the nodes always transmit at the full intensity measure $\rho$, and the resultant pulse process is a Poisson point process with intensity measure $\rho\times\lambda|_{[0,T]}$, where $\lambda$ is the Lebesgue measure. If we further assume that $\rho$ is a probability measure, this means that the pulses are generated by first generating the times of the pulses according to a Poisson process with rate $1$, and then generating their locations i.i.d. following $\rho$. The nodes control the values of $f(\mathbf{v},t,\eta,\mathbf{m})\in[0,1]$ to reduce the intensity at certain locations at certain time, so as to create a pattern that encodes the messages.

The simple case is when $\rho=\sum_{i=1}^{n_{\mathbf{v}}}\alpha_{i}\delta_{\mathbf{v}_{i}}$ consists of point masses at distinct locations $\mathbf{v}_{i}\in\mathbb{R}^{d}$ with magnitudes $\alpha_{i}>0$, which corresponds to a ``network of Poisson channels'' with $n_{\mathbf{v}}$ discrete nodes, where node $i$ has location $\mathbf{v}_{i}$ and peak power constraint $\alpha_{i}$. Let $N_{i}:[0,T]\to\mathbb{N}$, where $N_{i}(t)$ is the number of pulses emitted by node $\mathbf{v}_{i}$ at or before time $t$ (which is a counting process). At time $t$, node $\mathbf{v}_{i}$ has access to the values of $\eta_{i}(\tau)$ for $\tau\in[0,t)$, where
\[
\eta_{i}(\tau):=\sum_{j=1}^{n_{\mathbf{v}}}N_{j}(\tau-\Vert\mathbf{v}_{i}-\mathbf{v}_{j}\Vert)
\]
is the number of pulses that arrived at node $\mathbf{v}_{i}$ by time $\tau$ (let $N_{i}(\tau)=0$ if $\tau<0$; note that for a pulse emitted at $\mathbf{v}_{j}$ to arrive at $\mathbf{v}_{i}$ by time $\tau$, it must be emitted no later than time $\tau-\Vert\mathbf{v}_{i}-\mathbf{v}_{j}\Vert$), and decide to transmit at an intensity $\alpha_{i}f(\mathbf{v}_{i},t,\eta_{i},\mathbf{M})$, i.e., the instantaneous rate of the counting process $N_{i}$ at time $t$ is $\alpha_{i}f(\mathbf{v}_{i},t,\eta_{i},\mathbf{M})$ conditional on $(N_{i}(\tau))_{i\in[n_{\mathbf{v}}],\tau<t}$ and $\mathbf{M}$. Note that the processes $N_{i}$ are point processes where the instantaneous rate can depend on their past, similar to Hawkes processes \cite{daley2003introduction}. If a node $\mathbf{v}_{i}$ decide to use a non-adaptive strategy where $f(\mathbf{v}_{i},t,\eta_{i},\mathbf{M})$ does not depend on the history $\eta_{i}$, then $N_{i}$ will simply be a Poisson process with intensity function $t\mapsto f(\mathbf{v}_{i},t,0,\mathbf{M})$ (conditional on $\mathbf{M}$).

\smallskip{}

\section{Cut-Set Outer Bound}

We first prove a simple outer bound of the capacity region of a PPN. Intuitively, the rate $R_{i}$ of transmitting the message $M_{i}$ is limited by the amount of influence the nodes in $\mathcal{S}_{i}$ can exert on the pulse process. This is similar to cut-set bounds in network information theory \cite{elgamal2011network}.

\smallskip{}

\begin{thm}
[Cut-set outer bound]\label{thm:cutset}The capacity region of a PPN is a subset of the following region: 
\begin{equation}
\bar{\mathcal{R}}:=\bigg\{(R_{i})_{i}:\,\sum_{i\in G}R_{i}\le\frac{\rho(\bigcup_{i\in G}\mathcal{S}_{i})}{e},\,\forall G\subseteq[\ell]\bigg\}.\label{eq:cutset}
\end{equation}
\end{thm}
\begin{IEEEproof}
Fix $G\subseteq[\ell]$, and let $M:=(M_{i})_{i\in G}$, $\mathcal{S}:=\bigcup_{i\in G}\mathcal{S}_{i}$. A node in $\mathcal{D}_{i}$ ($i\in G$) observes a function of $N$ (where $N$ contains the location and time of every pulse), and must decode $M_{i}$ with probability $\ge1-\epsilon$. Hence, someone who knows the whole $N$ can decode $M$ with probability $\ge1-\ell\epsilon$.  By Fano's inequality \cite{fano1961transmission}, $I(M;N)\ge(1-\ell\epsilon)T\sum_{i\in G}R_{i}-\log2$. It is left to bound $I(M;N)$. Intuitively, by varying the transmission intensities, the nodes in $\mathcal{S}$ can influence $N|_{\mathcal{S}\times[0,T]}$ through a Poisson channel with peak power constraint $\rho(\mathcal{S})$, so its capacity is $\rho(\mathcal{S})/e$ \cite{kabanov1978capacity,davis1980capacity,wyner1988capacity,shamai1990capacity}. Hence, $I(M;N)\le T\rho(\mathcal{S})/e$, which gives $\sum_{i\in G}R_{i}\le\rho(\mathcal{S})/e$ by taking $\epsilon\to0$, $T\to\infty$. The rigorous proof that $I(M;N)\le T\rho(\mathcal{S})/e$ is deferred to Apendix \ref{subsec:pf_cutset}. 
\end{IEEEproof}

\smallskip{}

\section{Delay Alignment Inner Bound}

We then introduce a general technical inner bound. While this inner bound may appear complicated, it is useful for proving simpler bounds later in this paper.

\smallskip{}

\begin{thm}
[Delay alignment]\label{thm:align}Consider a PPN, $L>0$, and measurable functions $\phi_{i}:\mathcal{S}_{i}\to\mathbb{R}$ for $i\in[\ell]$ where $\bigcup_{i=1}^{\ell}\phi_{i}(\mathcal{S}_{i})$ is a bounded set. The rate tuple $(R_{i})_{i}$ is achievable if for $i\in[\ell]$,
\[
R_{i}<\frac{1}{L}C_{\mathrm{d}}\bigg(\int_{\mathcal{S}_{i}}\psi_{i}(\mathbf{u})\rho(\mathrm{d}\mathbf{u})\bigg),
\]
where 
\begin{align*}
\psi_{i}(\mathbf{u}) & :=\inf\bigg([0,\infty)\cap\\
 & \bigcup_{j\in[\ell],\,\tilde{\mathbf{u}}\in\mathcal{S}_{j},\,\mathbf{v}\in\mathcal{D}_{i}\cup(\{\tilde{\mathbf{u}}\}\cap\{\mathbf{u}\}),\,k\in\mathbb{Z}:\,i\neq j\;\mathrm{OR}\;k\neq0}\hspace*{-75pt}\big\{\phi_{j}(\tilde{\mathbf{u}},\mathbf{v})-\phi_{i}(\mathbf{u},\mathbf{v})+kL\big\}\bigg),
\end{align*}
$C_{\mathrm{d}}(\gamma)$ is the capacity of discrete time Poisson channel with peak power $\gamma$ (i.e., the channel with input $X\in[0,\gamma]$ and output $Y|X\sim\mathrm{Poi}(X)$), and $\phi_{i}(\mathbf{u},\mathbf{v}):=\phi_{i}(\mathbf{u})+\Vert\mathbf{v}-\mathbf{u}\Vert$.
\end{thm}
\smallskip{}

\begin{IEEEproof}
Fix a blocklength $n$. Intuitively, node $\mathbf{u}\in\mathcal{S}_{i}$ attempts to transmit message $M_{i}$ during the time slots $\mathcal{I}_{i,\mathbf{u},k}:=[\phi_{i}(\mathbf{u}),\,\phi_{i}(\mathbf{u})+\psi_{i}(\mathbf{u}))+kL$ for $k\in[n]$. There are $n$ time slots with length $\psi_{i}(\mathbf{u})$, with a separation $L-\psi_{i}(\mathbf{u})$ between consecutive slots. More precisely, let $f_{i}:[e^{nLR_{i}}]\times[n]\to[0,1]^{n}$ and $g_{i}:\mathbb{N}^{n}\to[e^{nLR_{i}}]$ be the encoding and decoding functions of a point-to-point code for the discrete-time Poisson channel with peak power $\gamma_{i}:=\int_{\mathcal{S}_{i}}\psi_{i}(\mathbf{u})\rho(\mathrm{d}\mathbf{u})$ and blocklength $n$ (i.e., the channel input is $\gamma_{i}f_{i}(M_{i},k)$ at the $k$-th time slot for $k\in[n]$). Such a code with vanishing error probability exists since $LR_{i}<C_{\mathrm{d}}(\gamma_{i})$. During time $t\in\mathcal{I}_{i,\mathbf{u},k}$,\footnote{Although $\mathcal{I}_{i,\mathbf{u},k}$ may contain negative time, if we requre that the time is nonnegative, we can simply shift the time of the whole scheme by a bounded amount.} node $\mathbf{u}\in\mathcal{S}_{i}$ will transmit pulses with intensity $\mu_{t}(\mathbf{u})=X_{i,k}:=f_{i}(M_{i},k)$. Note that the input symbol $X_{i,k}$ will be spread throughout nodes $\mathbf{u}\in\mathcal{S}_{i}$ and slots $\mathcal{I}_{i,\mathbf{u},k}$. Let $Y_{i,k}$ be the total number of pulses emitted by nodes $\mathbf{u}\in\mathcal{S}_{i}$ during $\mathcal{I}_{i,\mathbf{u},k}$, summed over $\mathbf{u}$. Then $X_{i,k}\to Y_{i,k}$ is a memoryless discrete-time Poisson channel with peak power $\gamma_{i}$.

By definition of $\psi_{i}(\mathbf{u})$, $\mathcal{I}_{i,\mathbf{u},k}\cap\mathcal{I}_{j,\mathbf{u},k'}$ for every $i\neq j$, $\mathbf{u}\in\mathcal{S}_{i}\cap\mathcal{S}_{j}$, $k,k'\in[n]$, so a node will not transmit two different messages at the same time, and the code scheme is valid. At receiver $\mathbf{v}\in\mathcal{D}_{i}$, the pulses transmitted from $\tilde{\mathbf{u}}\in\mathcal{S}_{j}$ during slot $\mathcal{I}_{j,\tilde{\mathbf{u}},k}$ will arrive at $\mathbf{v}$ during time $\mathcal{I}_{j,\tilde{\mathbf{u}},k}+\Vert\mathbf{v}-\tilde{\mathbf{u}}\Vert$. To guarantee that receiver can isolate the input symbol $f_{i}(M_{i},k)$ from nodes $\mathbf{u}\in\mathcal{S}_{i}$ and slots $\mathcal{I}_{i,\mathbf{u},k}$, we require $(\mathcal{I}_{i,\mathbf{u},k}+\Vert\mathbf{v}-\mathbf{u}\Vert)\cap(\mathcal{I}_{j,\tilde{\mathbf{u}},k'}+\Vert\mathbf{v}-\tilde{\mathbf{u}}\Vert)=\emptyset$ for every $\mathbf{u}\in\mathcal{S}_{i}$, $\tilde{\mathbf{u}}\in\mathcal{S}_{j}$, $k'\in[n]$ where $i=j$ and $k'\neq k$ (coming from the same encoding function $f_{i}$ on the same message $M_{i}$, but different slot $k'\neq k$), or $i\neq j$ (coming from a different encoding function $f_{j}(M_{j},k')$). This is also guaranteed by the definition of $\psi_{i}(\mathbf{u})$. Hence, receiver $\mathbf{v}\in\mathcal{D}_{i}$ knows $Y_{i,k}$ (which is the number of pulses arriving at $\mathbf{v}$ during time $\bigcup_{\mathbf{u}\in\mathcal{S}_{i}}(\mathcal{I}_{i,\mathbf{u},k}+\Vert\mathbf{v}-\mathbf{u}\Vert)$), and outputs $\hat{M}_{i}=g_{i}((Y_{i,k})_{k\in[n]})$. Note that all $\mathbf{v}\in\mathcal{D}_{i}$ output the same $\hat{M}_{i}$. We complete the proof by taking $n\to\infty$.
\end{IEEEproof}
\smallskip{}

\section{Single Message}

We study the simple case where there is only $\ell=1$ message. The cut-set outer bound (Theorem \ref{thm:cutset}) shows that the capacity is at most $\rho(\mathcal{S}_{1})/e$. We will show that this bound is tight for several cases.

\smallskip{}

\begin{thm}
[Single message]\label{thm:single}For a PPN where $\ell=1$, the capacity is $\rho(\mathcal{S}_{1})/e$ if  
\begin{align*}
\mathcal{W}:= & \big\{\Vert\mathbf{v}_{0}-\mathbf{u}_{0}\Vert-\Vert\mathbf{v}_{0}-\mathbf{u}_{1}\Vert-\Vert\mathbf{v}_{1}-\mathbf{u}_{0}\Vert+\Vert\mathbf{v}_{1}-\mathbf{u}_{1}\Vert:\\
 & \quad\quad\mathbf{u}_{0},\mathbf{u}_{1}\in\mathcal{S}_{1},\,\mathbf{v}_{0},\mathbf{v}_{1}\in\mathcal{D}_{1}\big\}
\end{align*}
is a finite set. Hence, the capacity is $\rho(\mathcal{S}_{1})/e$ if at least one of the following conditions hold:
\begin{itemize}
\item $|\mathcal{S}_{1}|=1$, i.e., only one transmitter node.
\item $|\mathcal{D}_{1}|=1$, i.e., only one receiver node.
\item $|\mathcal{S}_{1}|\le\aleph_{0}$ and $|\mathcal{D}_{1}|<\infty$, i.e., countably many transmitter nodes and finitely many receiver nodes.
\item $d=1$, and $\mathcal{D}_{1}-\mathcal{S}_{1}\subseteq[0,\infty)$ or $\mathcal{D}_{1}-\mathcal{S}_{1}\subseteq(-\infty,0]$, i.e., $\mathcal{S}_{1}$ lies completely on the left or on the right of $\mathcal{D}_{1}$.
\end{itemize}
\end{thm}
\smallskip{}

\begin{IEEEproof}
We first prove the special case $|\mathcal{S}_{1}|=1$. Invoke Theorem \ref{thm:align} with $\phi_{1}(\mathbf{u})=0$, we can achieve a rate $L^{-1}C_{\mathrm{d}}(L\rho(\mathcal{S}_{1}))$. Taking $L\to0$, and noting that $\lim_{L\to0}L^{-1}C_{\mathrm{d}}(L\rho)=\rho/e$ since a discrete-time Poisson channel approaches a continuous-time one as the time slot becomes shorter, we can approach the rate $\rho(\mathcal{S}_{1})/e$. Intuitively, the transmitter simply use a code for discrete-time Poisson channel. Each receiver receives a shifted version of the output process, and can reverse the shift and decode the message.

For the special case $|\mathcal{D}_{1}|=1$, letting $\mathcal{D}_{1}=\{\mathbf{v}\}$, we invoke Theorem \ref{thm:align} with $\phi_{1}(\mathbf{u})=-\Vert\mathbf{v}-\mathbf{u}\Vert$ to achieve a rate $L^{-1}C_{\mathrm{d}}(L\rho(\mathcal{S}_{1}))\to\rho(\mathcal{S}_{1})/e$ as $L\to0$. Intuitively, the transmitting node $\mathbf{u}\in\mathcal{S}_{1}$ shifts its time slots by $-\Vert\mathbf{v}-\mathbf{u}\Vert$, so all pulses in the same slot from different $\mathbf{u}$ arrive at $\mathbf{v}$ at approximately the same time.

We now give a sketch of the proof for the general case. Intuitively, we should design the time slots at each transmitter so that they overlap heavily when received at each receiver. Each time slot consists of a union of several intervals, approximately in the form $\mathcal{I}_{i}:=\bigcup_{j=0}^{a-1}[(jn+i)L,(jn+i+1)L)$ for $i=1,\ldots,n$, consisting of intervals of length $L$ shifted by an amount $nL$. For transmitter $\mathbf{u}\in\mathcal{S}_{1}$, it applies a code for the discrete-time Poisson channel on the time slots $\mathcal{I}_{i}-\Vert\mathbf{v}_{0}-\mathbf{u}\Vert$ for $i=1,\ldots,n$, where $\mathbf{v}_{0}\in\mathcal{D}_{1}$ is a fixed receiver. These time slots will be shifted by an amount $\Vert\mathbf{v}-\mathbf{u}\Vert$ after propagating from transmitter $\mathbf{u}\in\mathcal{S}_{1}$ to receiver $\mathbf{v}\in\mathcal{D}_{1}$, and become $\mathcal{I}_{i}-\Vert\mathbf{v}_{0}-\mathbf{u}\Vert+\Vert\mathbf{v}-\mathbf{u}\Vert$ for $i=1,\ldots,n$. Hence, we should ensure that
\begin{equation}
\Vert\mathbf{v}-\mathbf{u}\Vert-\Vert\mathbf{v}_{0}-\mathbf{u}\Vert-\Vert\mathbf{v}-\mathbf{u}'\Vert+\Vert\mathbf{v}_{0}-\mathbf{u}'\Vert\label{eq:pf_single}
\end{equation}
is approximately a multiple of $nL$ for every $\mathbf{u},\mathbf{u}'\in\mathcal{S}_{1}$, $\mathbf{v}\in\mathcal{D}_{1}$, so $\mathcal{I}_{i}-\Vert\mathbf{v}_{0}-\mathbf{u}\Vert+\Vert\mathbf{v}-\mathbf{u}\Vert$ and $\mathcal{I}_{i}-\Vert\mathbf{v}_{0}-\mathbf{u}'\Vert+\Vert\mathbf{v}-\mathbf{u}'\Vert$ overlaps heavily for every $\mathbf{u},\mathbf{u}'\in\mathcal{S}_{1}$, and the time slots ``interfere constructively'' at receiver $\mathbf{v}$. Therefore, we should choose $L$ such that $\mathcal{W}/(nL)$ is close to being a subset of $\mathbb{Z}$. This is possible by applying Dirichlet's theorem on simultaneous approximation \cite{schmidt1980diophantine} on the finite set $\mathcal{W}$. The complete proof of this case is included in Appendix \ref{subsec:single}. 

The case $|\mathcal{S}_{1}|,|\mathcal{D}_{1}|<\infty$ follows from $|\mathcal{W}|<\infty$. For the case $|\mathcal{S}_{1}|\le\aleph_{0}$ and $|\mathcal{D}_{1}|<\infty$, we apply the scheme on a finite subset $\tilde{\mathcal{S}}_{1}\subseteq\mathcal{S}_{1}$ with $\rho(\tilde{\mathcal{S}}_{1})$ arbitrarily close to $\rho(\mathcal{S}_{1})$.
\end{IEEEproof}
\smallskip{}

The condition $|\mathcal{S}_{1}|=1$ or $|\mathcal{D}_{1}|=1$ in Theorem \ref{thm:single} can be relaxed to requiring $\mathcal{S}_{1}$ or $\mathcal{D}_{1}$ to have a small diameter, with a weaker bound on the capacity.

\smallskip{}

\begin{prop}
\label{prop:small_S_D}For a PPN with $\ell=1$, the capacity is at least $C_{\mathrm{r}}(\rho(\mathcal{S}_{1}),\min\{\mathrm{di}(\mathcal{S}_{1}),\mathrm{di}(\mathcal{D}_{1})\})$, where
\[
C_{\mathrm{r}}(\gamma,\theta):=\sup_{L>\theta}\frac{1}{L}C_{\mathrm{d}}\big((L-\theta)\gamma\big),
\]
$C_{\mathrm{d}}$ is the capacity of the discrete-time Poisson channel (see Theorem \ref{thm:align}), and $\mathrm{di}(\mathcal{A}):=\sup_{\mathbf{u}_{1},\mathbf{u}_{2}\in\mathcal{A}}\Vert\mathbf{u}_{1}-\mathbf{u}_{2}\Vert$. Note that $C_{\mathrm{r}}(\gamma,0)=\gamma/e$.
\end{prop}
\begin{IEEEproof}
Applying Theorem \ref{thm:align} with $\phi_{1}(\mathbf{u})=0$ and $L>\mathrm{di}(\mathcal{S}_{1})$, since $|\phi_{j}(\tilde{\mathbf{u}},\mathbf{v})-\phi_{i}(\mathbf{u},\mathbf{v})|\le\mathrm{di}(\mathcal{S}_{1})$, the capacity is at least $L^{-1}C_{\mathrm{d}}((L-\mathrm{di}(\mathcal{S}_{1}))\rho(\mathcal{S}_{1}))$. Again, applying Theorem \ref{thm:align} with $\phi_{1}(\mathbf{u})=-\min_{\mathbf{v}\in\mathcal{D}_{1}}\Vert\mathbf{v}-\mathbf{u}\Vert$ and $L>\mathrm{di}(\mathcal{D}_{1})$, since $|\phi_{j}(\tilde{\mathbf{u}},\mathbf{v})-\phi_{i}(\mathbf{u},\mathbf{v})|\le\mathrm{di}(\mathcal{D}_{1})$, the capacity is at least $L^{-1}C_{\mathrm{d}}((L-\mathrm{di}(\mathcal{D}_{1}))\rho(\mathcal{S}_{1}))$. 
\end{IEEEproof}
\smallskip{}

Theorem \ref{thm:single} does not consider the possiblity of nodes outside of $\mathcal{S}_{1}$ acting as relays. In the next result, we consider using the nodes in a region ball $r\mathrm{B}^{d}+\mathbf{v}$ (with center $\mathbf{v}$ and radius $r$) as relays.  It implies that, if there exists an infinite power node $\mathbf{v}$ with $\rho(\{\mathbf{v}\})=\infty$, then the cut-set bound $\rho(\mathcal{S}_{1})/e$ is tight.

\smallskip{}

\begin{prop}
\label{prop:single_relay}For a PPN with $\ell=1$, using the same notations as Proposition \ref{prop:small_S_D}, the capacity is at least
\begin{equation}
\sup_{r\ge0,\,\mathbf{v}\in\mathbb{R}^{d}}\frac{1}{\frac{1}{C_{\mathrm{r}}(\rho(\mathcal{S}_{1}),2r)}+\frac{1}{C_{\mathrm{r}}(\rho(r\mathrm{B}^{d}+\mathbf{v}),2r)}}.\label{eq:B_relay_rate}
\end{equation}
In particular, taking $r=0$, the capacity is at least 
\begin{equation}
\sup_{\mathbf{v}\in\mathbb{R}^{d}}\frac{\rho(\mathcal{S}_{1})/e}{1+\rho(\mathcal{S}_{1})/\rho(\{\mathbf{v}\})}.\label{eq:single_relay_rate}
\end{equation}
Furthermore, if there exists $\mathbf{v}$ with $\rho(\{\mathbf{v}\})=\infty$, the capacity is $\rho(\mathcal{S}_{1})/e$.
\end{prop}
\smallskip{}

\begin{IEEEproof}
Fix $r\ge0$, $\mathbf{v}\in\mathbb{R}^{d}$. Let $C_{1}:=C_{\mathrm{r}}(\rho(\mathcal{S}_{1}),2r)$, $C_{2}:=C_{\mathrm{r}}(\rho(r\mathrm{B}^{d}+\mathbf{v}),2r)$. Let $\epsilon>0$. We split the time duration $[0,T]$ into two parts. First, during time $[0,\kappa T)$ (where $\kappa:=C_{2}/(C_{1}+C_{2})$), we apply Proposition \ref{prop:small_S_D} to allow $\mathcal{S}_{1}$ to transmit $M_{1}$ with $\kappa C_{1}T-\epsilon T$ nats to the relays $r\mathrm{B}^{d}+\mathbf{v}$, which can be performed with vanishing error probability as $T\to\infty$. During time $[\kappa T,T]$, we apply Proposition \ref{prop:small_S_D} to allow $r\mathrm{B}^{d}+\mathbf{v}$ to transmit $M_{1}$ with $(1-\kappa)C_{2}T-\epsilon T=\kappa C_{1}T-\epsilon T$ nats to the relay $\mathcal{D}_{1}$. The rate of this scheme is $\kappa C_{1}-\epsilon\to\kappa C_{1}$ as $\epsilon\to0$, which gives the rate (\ref{eq:B_relay_rate}). 

\end{IEEEproof}
\smallskip{}

\begin{rem}
Regarding whether the cut-set bound $\rho(\mathcal{S}_{1})/e$ is tight for $\ell=1$ in general even when $\mathcal{S}_{1},\mathcal{D}_{1}$ are infinite, one might suspect that this continues to hold by invoking the $|\mathcal{S}_{1}|,|\mathcal{D}_{1}|<\infty$ case in Theorem \ref{thm:single}, and letting the cardinalities approach infinity. Nevertheless, this argument does not work since it is impossible for (\ref{eq:pf_single}) to be approximately a multiple of $nL$ for every $\mathbf{u},\mathbf{u}'\in\mathcal{S}_{1}$, $\mathbf{v}\in\mathcal{D}_{1}$ if $\mathcal{S}_{1},\mathcal{D}_{1}$ are continuous regions. If we consider finite subsets $\mathcal{S}_{1}',\mathcal{D}_{1}'$ consisting of closely packed points, and apply the construction in Theorem \ref{thm:single}, then the time slots cannot overlap heavily for transmitters and receivers located between the points in $\mathcal{S}_{1}',\mathcal{D}_{1}'$. We conjecture that the cut-set bound $\rho(\mathcal{S}_{1})/e$ is not tight for $\ell=1$ in general.
\end{rem}

\smallskip{}

\section{Uniform PPN and Infinite-Power Relays}

In this section, we prove the main result in this paper, which is the tightness of the cut-set outer bound (\ref{eq:cutset}) for a uniform PPN where $\rho$ is a multiple of the Lebesgue measure, for any number of messages $\ell$ and any $\mathcal{S}_{i},\mathcal{D}_{i}$. For the special case where $\mathcal{S}_{1},\ldots,\mathcal{S}_{\ell}$ are disjoint, this means we can achieve any rate $R_{i}<\rho(\mathcal{S}_{i})/e$ for $i\in[\ell]$. Each $\mathcal{S}_{i}$ can transmit to $\mathcal{D}_{i}$ at the maximum rate $\rho(\mathcal{S}_{i})/e$ simultaneously. There is no penalty due to interference between different $\mathcal{S}_{i}$'s.

Before we prove this result, we note that if there are several infinite-power nodes $\mathbf{v}_{1},\ldots,\mathbf{v}_{k}\in\mathbb{R}^{d}$ (i.e., $\rho(\{\mathbf{v}_{i}\})=\infty$), then they can work together to locate a pulse emitted by any node $\mathbf{u}\in\mathbb{R}^{d}$ at any time $t$, since they can exchange the information of the times at which the pulse arrives at the nodes $\mathbf{v}_{1},\ldots,\mathbf{v}_{k}$, and use these times to solve $(\mathbf{u},t)$. This is possible if $k$ is large enough, and if $\mathbf{v}_{1},\ldots,\mathbf{v}_{k}$ do not lie in some low-dimensional manifold that makes the equation unsolvable. If these infinite-power nodes broadcast their information, every node can recover the source and time of the pulse. Hence, with enough infinite-power nodes acting as relays, every node can solve the sources and times of every pulse emitted in the PPN.

However, there are no infinite-power nodes in a uniform PPN. Fortunately, it has ``infinite-power ideal points'' which are in the form ``$\omega\mathbf{w}$'' where $\mathbf{w}\in\mathrm{S}^{d-1}$, indicating an infinitely-far point in the direction $\mathbf{w}$. The neighborhood of $\omega\mathbf{w}$ consists of all nodes $\mathbf{u}$ with $\mathbf{u}/\Vert\mathbf{u}\Vert\approx\mathbf{w}$ and $\Vert\mathbf{u}\Vert\gg1$. The total power of the neighborhood is infinite, and hence we can use these ideal points as relay. The set of finite and ideal points is defined as follows.

\smallskip{}

\begin{defn}
[Radially-compactified space]\label{def:radially}The $d$-dimensional \emph{radially-compactified space} is denoted as $\mathbb{R}^{d}\cup\omega\mathrm{S}^{d-1}$, where each element is either a \emph{finite point} in $\mathbb{R}^{d}$, or an \emph{ideal point} $\omega\mathbf{w}$ (where $\mathbf{w}\in\mathrm{S}^{d-1}$) representing an infinitely-far point in the direction $\mathbf{w}$ (here $\omega$ is a notation indicating that $\omega\mathbf{w}$ is an ideal point; $\omega$ is not a number).\footnote{Unlike the projective space, $\omega\mathbf{w}$ and $-\omega\mathbf{w}$ are considered different.} It is embedded in $\mathrm{S}^{d}$ via the map $\mathrm{emb}:\mathbb{R}^{d}\cup\omega\mathrm{S}^{d-1}\to\mathrm{S}^{d}$,
\[
\mathrm{emb}(\mathbf{x}):=\begin{cases}
\frac{[\mathbf{x},1]}{\Vert[\mathbf{x},1]\Vert} & \mathrm{if}\;\mathbf{x}\in\mathbb{R}^{d},\\{}
[\mathbf{w},0] & \mathrm{if}\;\mathbf{x}=\omega\mathbf{w},
\end{cases}
\]
where $[\mathbf{x},1]\in\mathbb{R}^{d+1}$ is the concatenation of $\mathbf{x}$ and $1$. It is equipped with the metric
\[
\angle(\mathbf{x},\mathbf{y}):=\mathrm{arccos}\big(\langle\mathrm{emb}(\mathbf{x}),\mathrm{emb}(\mathbf{y})\rangle\big),
\]
making it a compact topological space. For $\mathbf{x}\in\mathbb{R}^{d}\cup\omega\mathrm{S}^{d-1}$, $\mathbf{u}\in\mathbb{R}^{d}$, define the \emph{relative distance} as
\[
\mathrm{rd}(\mathbf{x},\mathbf{u}):=\begin{cases}
\Vert\mathbf{u}-\mathbf{x}\Vert-\Vert\mathbf{x}\Vert & \mathrm{if}\;\mathbf{x}\in\mathbb{R}^{d},\\
-\langle\mathbf{w},\mathbf{u}\rangle & \mathrm{if}\;\mathbf{x}=\omega\mathbf{w}.
\end{cases}
\]
Note that $\mathrm{rd}(\mathbf{x},\mathbf{0})=0$, and $\mathrm{rd}(\mathbf{x},\mathbf{u})$ is continuous in $(\mathbf{x},\mathbf{u})$.
\end{defn}
\smallskip{}

The idea of the scheme is to use infinite-power (finite/ideal) points to locate the source of every pulse emitted. For a finite point $\mathbf{x}\in\mathbb{R}^{d}$, and a pulse emitted by $\mathbf{u}\in\mathbb{R}^{d}$ at time $t$, the node $\mathbf{x}$ can only know the arrival time $\Vert\mathbf{u}-\mathbf{x}\Vert+t$. More generally, for a finite or ideal point $\mathbf{x}$, it can only know $\mathrm{rd}(\mathbf{x},\mathbf{u})+t$. Hence, for the localization to be successful, we need a set of infinite-power points $\mathcal{E}$ which can recover $\mathbf{u},t$ from the values of $\mathrm{rd}(\mathbf{x},\mathbf{u})+t$ for $\mathbf{x}\in\mathcal{E}$. This is captured by the following definition.

\smallskip{}

\begin{defn}
[Affine distinguishment]\label{def:distinguish}Given a finite set $\mathcal{E}\subseteq\mathbb{R}^{d}\cup\omega\mathrm{S}^{d-1}$ and a set $\mathcal{A}\subseteq\mathbb{R}^{d}$, we say that $\mathcal{E}$ \emph{affinely distinguishes }$\mathcal{A}$ if the function $\mathcal{A}\times\mathbb{R}\to\mathbb{R}^{\mathcal{E}}$, $(\mathbf{u},t)\mapsto(\mathrm{rd}(\mathbf{x},\mathbf{u})+t)_{\mathbf{x}\in\mathcal{E}}$ is injective. 
\end{defn}
\smallskip{}

We discuss some special cases:
\begin{itemize}
\item If $\mathcal{E}\subseteq\omega\mathrm{S}^{d-1}$, letting $\mathcal{E}=\{\omega\mathbf{w}_{1},\ldots,\omega\mathbf{w}_{k}\}$ where $\mathbf{w}_{i}\in\mathrm{S}^{d-1}$, $\mathcal{E}$ affinely distinguishes $\mathbb{R}^{d}$ if and only if the $k\times(d+1)$ matrix formed by the rows $[\mathbf{w}_{i},1]\in\mathbb{R}^{d+1}$ for $i\in[k]$ has rank $d+1$, if and only if $\mathbf{w}_{1},\ldots,\mathbf{w}_{k}$ do not lie in the same $(d-1)$-dimensional affine subspace of $\mathbb{R}^{d}$. 
\item If $d=1$, then $\mathcal{E}$ affinely distinguishes $\{u\in\mathbb{R}:\,\min\mathcal{E}\le u\le\max\mathcal{E}\}$. In particular, $\{-\omega,\omega\}$ affinely distinguishes $\mathbb{R}$.
\end{itemize}
The main result of this paper shows that, as long as the infinite-power points affinely distinguishes $\bigcup_{i=1}^{\ell}\mathcal{S}_{i}$ even after being partitioned into two parts, then the capacity region coincides with the cut-set outer bound. This encompasses the case for uniform PPN, and also the case with enough infinite-power nodes. The proof is in Appendix \ref{subsec:pf_enough_infinite}.

\smallskip{}

\begin{thm}
[Enough infinite-power points]\label{thm:enough_infinite}For a PPN, we say that $\mathbf{x}\in\mathbb{R}^{d}\cup\omega\mathrm{S}^{d-1}$ is an \emph{infinite-power point} if
\[
\inf_{\epsilon>0}\rho\left(\left\{ \mathbf{u}\in\mathbb{R}^{d}:\,\angle(\mathbf{x},\mathbf{u})\le\epsilon\right\} \right)=\infty.
\]
The capacity region coincides with the cut-set outer bound (\ref{eq:cutset}) if there exists a finite set of infinite-power points $\mathcal{E}\subseteq\mathbb{R}^{d}\cup\omega\mathrm{S}^{d-1}$ such that for every partition $\{\mathcal{E}_{1},\mathcal{E}_{2}\}$ of $\mathcal{E}$, at least one of $\mathcal{E}_{1},\mathcal{E}_{2}$ affinely distinguishes $\bigcup_{i=1}^{\ell}\mathcal{S}_{i}$.  
\end{thm}
\smallskip{}

We present some consequences of the theorem. The proofs are straightforward and omitted.
\begin{cor}
The capacity region coincides with the cut-set outer bound for the following cases:
\begin{itemize}
\item Uniform PPN where $\rho=\gamma\lambda$ for some $\gamma>0$.
\item There exists $r,\gamma>0$ such that $\rho(r\mathrm{B}^{d}+\mathbf{v})\ge\gamma(\Vert\mathbf{v}\Vert+1)^{-d}$ for every $\mathbf{v}\in\mathbb{R}^{d}$.\footnote{The number of balls of radius $r$ that can be packed in $\{\mathbf{u}\in\mathbb{R}^{d}:\angle(\omega\mathbf{w},\mathbf{u})\le\epsilon,\,2^{n-1}<\Vert\mathbf{u}\Vert\le2^{n}\}$ is $\Omega(2^{nd})$ as $n\to\infty$ for any fixed $\epsilon,r$, and each of these ball has $\rho$-measure $\ge\gamma(2^{n}+1)^{-d}$. Summing over $n$, $\rho(\{\mathbf{u}:\angle(\omega\mathbf{w},\mathbf{u})\le\epsilon\})=\infty$ for every $\mathbf{w}\in\mathrm{S}^{d-1}$.} In particular, this holds when the nodes form a lattice and have the same power. 
\item For a PPN where there are countably many nodes with the same power which form a homogeneous Poisson point process over $\mathbb{R}^{d}$, i.e., letting $\mathbf{X}_{1},\mathbf{X}_{2},\ldots\in\mathbb{R}^{n}$ be a Poisson point process with intensity measure $\gamma\lambda$, we take $\rho=\sum_{k=1}^{\infty}\alpha\delta_{\mathbf{X}_{k}}$ (where $\alpha,\gamma>0$), the result holds almost surely for this PPN.\footnote{This is because with probability $1$, $\rho(\{\mathbf{u}\in\mathbb{R}^{d}:\,\angle(\omega(\mathbf{x}/\Vert\mathbf{x}\Vert),\mathbf{u})\le1/n\})=\infty$ holds for every $n\in\mathbb{N}$ and $\mathbf{x}\in\mathbb{Z}^{d}$, so every ideal point $\omega\mathbf{w}$ is an infinite-power point.}
\end{itemize}
\end{cor}
\smallskip{}

\section{Extensions}\label{sec:extensions}

There are several extensions of the PPN which were not discussed before for the sake of simplicity. We briefly discuss them in this section.

\subsection{Spreading Exponent}\label{subsec:exponent}

We assumed that a pulse emitted by $\mathbf{u}\in\mathbb{R}^{d}$ at time $t$ spreads like a ball $(\tau-t)\mathrm{B}^{d}+\mathbf{u}$ of radius proportional to the elapsed time $\tau-t$ as time $\tau$ progresses. We may generalize this to $(\tau-t)^{\beta}\mathrm{B}^{d}+\mathbf{u}$, where $\beta>0$ is the \emph{spreading exponent}. More precisely, we modify the cone $\mathcal{C}$ in (\ref{eq:mu_t}) and (\ref{eq:decoding}) to $\mathcal{C}:=\{(\mathbf{w},\tau)\in\mathbb{R}^{d}\times\mathbb{R}:\,\Vert\mathbf{w}\Vert^{1/\beta}\le\tau\}$. The original PPN corresponds to $\beta=1$, which is the spreading exponent for acoustic communication (\ref{eq:acoustic}), or more generally, a pulse with a constant speed. If we instead consider molecular communication under the porous medium equation \cite{vazquez2006porous}, then we have $\beta=1/(d(m-1)+2)$ in (\ref{eq:porous}), where $m>1$ is the porous medium exponent. 

Some results in this paper continue to hold after straightforward modifications. The cut-set outer bound (Theorem \ref{thm:cutset}) still holds since it does not depend on the propagation of pulses. Theorem \ref{thm:align} holds after changing the definition of $\phi_{i}(\mathbf{u},\mathbf{v})$ to $\phi_{i}(\mathbf{u},\mathbf{v}):=\phi_{i}(\mathbf{u})+\Vert\mathbf{v}-\mathbf{u}\Vert^{1/\beta}$. Theorem \ref{thm:single} holds after changing the definition of $\mathcal{W}$ by replacing $\Vert\cdot\Vert$ by $\Vert\cdot\Vert^{1/\beta}$, and the consequence about $|\mathcal{S}_{1}|=1$ or $|\mathcal{D}_{1}|=1$ or ($|\mathcal{S}_{1}|\le\aleph_{0}$ and $|\mathcal{D}_{1}|<\infty$) still hold, though the consequence about $d=1$ no longer holds. The proofs work by simply replacing all instances of $\Vert\cdot\Vert$ by $\Vert\cdot\Vert^{1/\beta}$ in the original proofs. Propositions \ref{prop:small_S_D} and \ref{prop:single_relay} require some less elegant modifications to accommodate the nonlinear dependency on the distance. 

It is of interest to study whether Theorem \ref{thm:enough_infinite} continues to hold for uniform PPN with $\beta\neq1$. The neighbors of an ideal point no longer have similar behaviors, so we cannot group them together to form an infinite-power point. We conjecture that the cut-set bound is still tight for uniform PPN. 

\subsection{Presence of Detector and Self-Interference}

The definition of PPN allows the encoding and decoding functions $f,g$ at every node $\mathbf{v}\in\mathbb{R}^{d}$ and time $t\in[0,T]$ to depend on the detection history $\eta(\tau)=N((\mathbf{v},\tau)-\mathcal{C})$ for $\tau<t$. We can generalize PPN to allow some nodes to be unable to detect pulses, or unable to observe their own pulses. Let $\alpha:\mathbb{R}^{d}\to\mathbb{N}$ and $\kappa:\mathbb{R}^{d}\to\mathbb{N}$ be the \emph{self-detection coefficient function} and the \emph{incoming-detection coefficient function}, respectively, which are both measurable functions. Then (\ref{eq:mu_t}) will be generalized to $\mu_{t}(\mathbf{v}):=f(\mathbf{v},t,\eta_{\mathbf{v},t}(\tau),\mathbf{M})$, where
\begin{align*}
\eta_{\mathbf{v},t}(\tau) & :=\alpha(\mathbf{v})N(\{\mathbf{v}\}\times[0,\tau])\\
 & \quad+\kappa(\mathbf{v})N\big(((\mathbf{v},\tau)-\mathcal{C})\backslash(\{\mathbf{v}\}\times[0,\tau])\big).
\end{align*}
for $\eta<t$, and $\eta_{\mathbf{v},t}(\tau):=\sup_{\tau'<t}\eta_{\mathbf{v},t}(\tau')$ for $\tau\ge t$. Note that $N(\{\mathbf{v}\}\times[0,\tau])$ is the number of pulses transmitted by $\mathbf{v}$ up to time $\tau$. This generalization allows 5 kinds of nodes: \emph{normal nodes} with $(\alpha(\mathbf{v}),\kappa(\mathbf{v}))=(1,1)$ as in the previous definition of PPN, \emph{non-detecting nodes} with $(\alpha(\mathbf{v}),\kappa(\mathbf{v}))=(0,0)$ which cannot observe any pulse, \emph{non-self-detecting nodes} with $(\alpha(\mathbf{v}),\kappa(\mathbf{v}))=(0,1)$ which do not detect their own pulses, \emph{self-detection-only nodes} with $(\alpha(\mathbf{v}),\kappa(\mathbf{v}))=(1,0)$ which only have feedback on their own pulses, and \emph{non-self-interfering nodes} with $(\alpha(\mathbf{v}),\kappa(\mathbf{v}))=(2,1)$ that can differentiate between its own pulses and other pulses,\footnote{Node $\mathbf{v}$ can find its own pulses by noting the time when $\eta_{\mathbf{v},t}(\tau)$ jumps by $2$, and other pulses by noting the time when $\eta_{\mathbf{v},t}(\tau)$ jumps by $1$.} which facilitates full-duplex transmission.

The cut-set outer bound (Theorem \ref{thm:cutset}) continues to hold under this generalization since it does not depend on the detection capabilities of nodes. Theorem \ref{thm:align} requires $\mathcal{D}_{i}$ to be normal or non-self-interfering. Theorem \ref{thm:single} requires $\mathcal{D}_{1}$ to be normal, non-self-detecting or non-self-interfering. Theorem \ref{thm:enough_infinite} requires all nodes to be normal or non-self-interfering.

Proposition \ref{prop:single_relay} can be strengthened when the relays in $r\mathrm{B}^{d}+\mathbf{v}$ are non-self-detecting or non-self-interfering. In this case, there is no need to divide the scheme into two parts, and we can allow $\mathcal{S}_{1}$ to transmit to the relays and allow the relays to transmit to $\mathcal{D}_{1}$ simultaneously. We only have to modify the decoding function at $\mathcal{D}_{1}$ to treat the transmission from $\mathcal{S}_{1}$ as noise. Hence, for the transmission from the relays to $\mathcal{D}_{1}$, we should utilize a code for the discrete-time Poisson channel with dark current (which is the interference from $\mathcal{S}_{1}$).

\smallskip{}

\subsection{Dark Current}

We may consider the presence of dark current, similar to previous works on the Poisson channel \cite{kabanov1978capacity,davis1980capacity,wyner1988capacity,shamai1990capacity}. The dark current power measure is a sigma-finite measure $\nu$ over $\mathbb{R}^{d}$, where pulses are emitted spontaneously according to a Poisson process with intensity measure $\nu\times\lambda|_{[0,T]}$. For the pulse process, the conditional intensity measure $\mu_{t}\rho$ in (\ref{eq:mu_t}) is modified to $\mu_{t}\rho+\nu$.  Coding theorems for PPN with dark current are left for future studies.

\smallskip{}

\subsection{Average Power Constraint}

We may also impose an average power constraint, similar to previous works on the Poisson channel \cite{kabanov1978capacity,davis1980capacity,wyner1988capacity,shamai1990capacity}. In addition to $\rho$ which is the peak power measure, we also have a measure $\theta\le\rho$ which is the average power measure. This means that the total transmission intensity of nodes in $\mathcal{A}\subseteq\mathbb{R}^{d}$ throughout the scheme with duration $T$ is at most $T\theta(\mathcal{A})$. More precisely, we require that, for every measurable $\mathcal{A}\subseteq\mathbb{R}^{d}$, the conditional intensity function (\ref{eq:mu_t}) satisfies $\int_{0}^{T}\int_{\mathcal{A}}\mu_{t}(\mathbf{v})\rho(\mathrm{d}\mathbf{v})\mathrm{d}t\le T\theta(\mathcal{A})$ almost surely. Coding theorems for PPN with average power constraint are left for future studies. 

\section{Acknowledgements}

This work was partially supported by a grant from the Research Grants Council of the Hong Kong Special Administrative Region, China {[}Project No: CUHK 14209823 (GRF){]}. The author thanks Raymond Yeung for the insightful discussion.

AI tools (Claude Opus 5.5 and GPT-6 Luna) were used only as a search tool for finding relevant previous papers and potential applications. AI was not used for generating any part of this paper or deriving any result. We believe that it requires human creativity to come up with a new setting with fundamental differences compared to existing works, and we prefer not to rely on AI for this task.

\smallskip{}

\appendix{}

\subsection{Remainder of the Proof of Theorem \ref{thm:cutset}}\label{subsec:pf_cutset}

Let $M:=(M_{i})_{i\in G}$, $\bar{M}:=(M_{i})_{i\notin G}$, and write $\mathbf{M}:=(M_{i})_{i\in\ell}=(M,\bar{M})$. We have $I(M;N)\le I(M;N|\bar{M})$ since $I(M;\bar{M})=0$. Fix $\bar{m}$ in the range of $\bar{M}$. To bound $I(M;N|\bar{M}=\bar{m})$, note that $I(M;N|\bar{M}=\bar{m})=\inf_{Q}\mathbb{E}_{M}[D(P_{N|\mathbf{M}}(\cdot|M,\bar{m})\Vert Q)]$, where $D$ is the KL divergence, and $Q$ ranges over distributions of regular marked point processes over $\mathbb{R}^{d}\times[0,T]$. We consider $Q$ to be the distribution of the pulse process $N$ if $\bar{M}=\bar{m}$, and  every node $\mathbf{v}\in\mathcal{S}$ decide to transmit at constant intensity $\mu_{t}(\mathbf{v})=1/e$ regardless of the messages and history (the scheme for nodes outside $\mathcal{S}$ is unchanged). This modified encoding function is 
\[
\tilde{f}(\mathbf{v},t,\eta,\mathbf{m}):=\begin{cases}
1/e & \mathrm{if}\;\mathbf{v}\in\mathcal{S},\\
f(\mathbf{v},t,\eta,\mathbf{m}) & \mathrm{if}\;\mathbf{v}\notin\mathcal{S},
\end{cases}
\]
which induces the modified distribution $Q$ of the pulse process. Note that the pulses induced by the modified encoding function does not depend on $M$, since only the nodes in $\mathcal{S}$ know $M$, but they decide to use a constant intensity. Our goal is to show that the modification does not significantly change the pulse process by bounding the KL divergence, so the pulses do not change significantly regardless of whether $M$ can influence the pulses.

To compute $D(P_{N|\mathbf{M}}(\cdot|\mathbf{m})\Vert Q)$ for any fixed $\mathbf{m}=(m,\bar{m})$, using the formula of the log likelihood of marked point process \cite[Prop. 7.3.III]{daley2003introduction}, the log likelihood of the realization of pulses $(\mathbf{v}_{i},t_{i})_{i\in[n]}$ (i.e., the likelihood that there are $n$ pulses with locations $\mathbf{v}_{i}$ and times $t_{i}$) given  $\mathbf{M}=\mathbf{m}$, if the encoding function $f$ is used, is
\begin{align*}
 & \sum_{i=1}^{n}\log f(\mathbf{v}_{i},t_{i},\eta_{\mathbf{v}_{i},t_{i}},\mathbf{m})\\
 & \;-\int_{0}^{T}\int_{\mathbb{R}^{d}}f(\mathbf{v},t,\eta_{\mathbf{v},t},\mathbf{m})\rho(\mathrm{d}\mathbf{v})\mathrm{d}t,
\end{align*}
where $\eta_{\mathbf{v},t}:[0,t)\to\mathbb{N}$, $\eta_{\mathbf{v},t}(\tau):=|\{i\in[n]:(\mathbf{v}_{i},t_{i})\in(\mathbf{v},\tau)-\mathcal{C}\}|$ is the number of pulses received at node $\mathbf{v}$ by time $t$. Hence, the log likelihood ratio between the case if $f$ is used an the case if $\tilde{f}$ is used is 
\begin{align}
 & \sum_{i=1}^{n}\log\frac{f(\mathbf{v}_{i},t_{i},\eta_{\mathbf{v}_{i},t_{i}},\mathbf{m})}{\tilde{f}(\mathbf{v}_{i},t_{i},\eta_{\mathbf{v}_{i},t_{i}},\mathbf{m})}\nonumber \\
 & \;\;-\int_{0}^{T}\int_{\mathbb{R}^{d}}\big(f(\mathbf{v},t,\eta_{\mathbf{v},t},\mathbf{m})-\tilde{f}(\mathbf{v},t,\eta_{\mathbf{v},t},\mathbf{m})\big)\rho(\mathrm{d}\mathbf{v})\mathrm{d}t\nonumber \\
 & \stackrel{(a)}{=}\sum_{i:\,\mathbf{v}_{i}\in\mathcal{S}}\log\big(ef(\mathbf{v}_{i},t_{i},\eta_{\mathbf{v}_{i},t_{i}},\mathbf{m})\big)\nonumber \\
 & \;\;-\int_{0}^{T}\int_{\mathcal{S}}\big(f(\mathbf{v},t,\eta_{\mathbf{v},t},\mathbf{m})-1/e\big)\rho(\mathrm{d}\mathbf{v})\mathrm{d}t\nonumber \\
 & \stackrel{(b)}{\le}|\{i:\mathbf{v}_{i}\in\mathcal{S}\}|\nonumber \\
 & \;\;-\int_{0}^{T}\int_{\mathcal{S}}f(\mathbf{v},t,\eta_{\mathbf{v},t},\mathbf{m})\rho(\mathrm{d}\mathbf{v})\mathrm{d}t+\frac{T\rho(\mathcal{S})}{e},\label{eq:pf_cutset_ub}
\end{align}
where (a) is because $f$ and $\tilde{f}$ matches when $\mathbf{v}\notin\mathcal{S}$, and (b) is by $f(\cdots)\le1$.

We now randomize the points according to the case if $f$ is used. Let the points in $N$ be $(\mathbf{V}_{i},T_{i})_{i\in[N(\mathbb{R}^{d})]}$ which are random. Define $\eta_{\mathbf{v},t}$ using $(\mathbf{V}_{i},T_{i})_{i}$ instead of $(\mathbf{v}_{i},t_{i})_{i}$. By the definition of conditional intensity function \cite[Def. 7.3.II]{daley2003introduction},
\begin{align*}
 & \frac{1}{\mathrm{d}t}\mathbb{E}\Big[N(\mathcal{S}\times[t,t+\mathrm{d}t)\,\Big|\,N|_{\mathbb{R}^{d}\times[0,t)},\mathbf{M}=\mathbf{m}\Big]\\
 & =\int_{\mathcal{S}}f(\mathbf{v},t,\eta_{\mathbf{v},t},\mathbf{m})\rho(\mathrm{d}\mathbf{v}).
\end{align*}
Integrating both sides,
\begin{align*}
 & \mathbb{E}[|\{i:\mathbf{V}_{i}\in\mathcal{S}\}|\,|\,\mathbf{M}=\mathbf{m}]\\
 & =\mathbb{E}[N(\mathcal{S}\times[0,T])\,|\,\mathbf{M}=\mathbf{m}]\\
 & =\int_{0}^{T}\mathbb{E}[N(\mathcal{S}\times[t,t+\mathrm{d}t))\,|\,\mathbf{M}=\mathbf{m}]\\
 & =\int_{0}^{T}\mathbb{E}\bigg[\int_{\mathcal{S}}f(\mathbf{v},t,\eta_{\mathbf{v},t},\mathbf{m})\rho(\mathrm{d}\mathbf{v})\,\bigg|\,\mathbf{M}=\mathbf{m}\bigg]\mathrm{d}t\\
 & =\mathbb{E}\bigg[\int_{0}^{T}\int_{\mathcal{S}}f(\mathbf{v},t,\eta_{\mathbf{v},t},\mathbf{m})\rho(\mathrm{d}\mathbf{v})\mathrm{d}t\,\bigg|\,\mathbf{M}=\mathbf{m}\bigg].
\end{align*}
Hence, the expectation of (\ref{eq:pf_cutset_ub}) (which upper-bounds the expected log likelihood ratio, i.e., $D(P_{N|\mathbf{M}}(\cdot|\mathbf{m})\Vert Q)$) is $T\rho(\mathcal{S})/e$. We conclude that $I(M;N)\le T\rho(\mathcal{S})/e$. The result follows from Fano's inequality \cite{fano1961transmission}.

\subsection{Remainder of the Proof of Theorem \ref{thm:single}}\label{subsec:single}

Before we prove the general case in Theorem \ref{thm:single}, we first extend Theorem \ref{thm:align} by combining several time slots together.

\smallskip{}

\begin{thm}
[Combined delay alignment]\label{thm:align_group}Consider a PPN, $L>0$, measurable functions $\phi_{i}:\mathcal{S}_{i}\to\mathbb{R}$ where $\bigcup_{i=1}^{\ell}\phi_{i}(\mathcal{S}_{i})$ is a bounded set, $b_{i},n_{i}\in\mathbb{N}$, and sets $\mathcal{G}_{i,a}\subseteq[0:b_{i}-1]$ for $i\in[\ell]$, $a\in[n_{i}]$ such that $\mathcal{G}_{i,1},\ldots,\mathcal{G}_{i,n_{i}}$ are disjoint. Using the same notations as Theorem \ref{thm:align}, the rate tuple $(R_{i})_{i}$ is achievable if for $i\in[\ell]$,
\[
R_{i}<\frac{n_{i}}{Lb_{i}}C_{\mathrm{d}}\bigg(\Big(\min_{j\in[n_{i}]}|\mathcal{G}_{i,j}|\Big)\int_{\mathcal{S}_{i}}\psi_{i}(\mathbf{u})\rho(\mathrm{d}\mathbf{u})\bigg),
\]
where 
\begin{align*}
\psi_{i}(\mathbf{u}) & :=\inf\bigg([0,\infty)\cap\\
 & \bigcup_{j\in[\ell],\,\tilde{\mathbf{u}}\in\mathcal{S}_{j},\,\mathbf{v}\in\mathcal{D}_{i}\cup(\{\tilde{\mathbf{u}}\}\cap\{\mathbf{u}\}),\,k\in\mathbb{Z}:\cdots}\hspace*{-55pt}\big\{\phi_{j}(\tilde{\mathbf{u}},\mathbf{v})-\phi_{i}(\mathbf{u},\mathbf{v})+kL\big\}\bigg),
\end{align*}
where the ``$\cdots$'' denotes the condition ``$i\neq j$ or (there exists $a,a'\in[n_{i}]$, $a\neq a'$ such that $k\in\mathcal{G}_{i,a}-\mathcal{G}_{i,a'}+b_{i}\mathbb{Z}$) or (there exists $a\in[n_{i}]$ such that $k\in\mathcal{G}_{i,a}-\mathcal{G}_{i,a}+b_{i}(\mathbb{Z}\backslash\{0\})$)''.
\end{thm}
\smallskip{}

\begin{IEEEproof}
We use the same coding scheme as in Theorem \ref{thm:align}, except that we now combine some time slots together. Node $\mathbf{u}\in\mathcal{S}_{i}$ use the slots $\tilde{\mathcal{I}}_{i,\mathbf{u},a,k'}:=\bigcup_{k\in\mathcal{G}_{i,a}}\mathcal{I}_{i,\mathbf{u},k+k'b_{i}}$ for $a\in[n_{i}]$, $k'\in[0:\lfloor n/b_{i}\rfloor-1]$. Using the same steps as in the proof of Theorem \ref{thm:align}, we can show that the time slots for different messages do not intersect at every receiver. Let $\gamma_{i}:=(\min_{j\in[n_{i}]}|\mathcal{G}_{i,j}|)\int_{\mathcal{S}_{i}}\psi_{i}(\mathbf{u})\rho(\mathrm{d}\mathbf{u})$. There are $n_{i}\lfloor n/b_{i}\rfloor$ time slots taking a total of $nL$ amount of time, transmitting at a rate $C_{\mathrm{d}}(\gamma_{i})$ per time slot. Hence, the rate is $n_{i}\lfloor n/b_{i}\rfloor C_{\mathrm{d}}(\gamma_{i})/(nL)\to n_{i}C_{\mathrm{d}}(\gamma_{i})/(Lb_{i})$ as $n\to\infty$.
\end{IEEEproof}
\smallskip{}

We now give the proof of the general case in Theorem \ref{thm:single}.

\smallskip{}

\begin{IEEEproof}
[Proof of the general case in Theorem \ref{thm:single}]As in Theorem \ref{thm:align_group}, each time slot will consist of a union of several intervals. Fix any $\mathbf{v}_{0}\in\mathcal{D}_{1}$. Let $\zeta:=\max\{2\sup_{\mathbf{u}\in\mathcal{S}_{1}\cup\mathcal{D}_{1}}\Vert\mathbf{u}\Vert,1\}$. Let $L>0$,  $b_{1},n_{1}\in\mathbb{N}$ with $b_{1}/n_{1}\in\mathbb{N}$. Let $m:=\lfloor(b_{1}-8\zeta L^{-1})/n_{1}\rfloor$, so $(b_{1}-n_{1}m)L\ge8\zeta$. Let $\mathcal{G}_{1,a}:=n_{1}\cdot[0:m-1]+(a-1)$ for $a\in[n_{1}]$. Invoking Theorem \ref{thm:align_group} on $\phi_{1}(\mathbf{u})=-\Vert\mathbf{v}_{0}-\mathbf{u}\Vert$, we can achieve 
\[
R_{1}<\frac{n_{1}}{Lb_{1}}C_{\mathrm{d}}\bigg(m\int_{\mathcal{S}_{1}}\psi_{1}(\mathbf{u})\rho(\mathrm{d}\mathbf{u})\bigg),
\]
where
\begin{align*}
\psi_{1}(\mathbf{u}) & =\inf\bigg([0,\infty)\cap\\
 & \quad\bigcup_{\tilde{\mathbf{u}}\in\mathcal{S}_{1},\,\mathbf{v}\in\mathcal{D}_{1}\cup(\{\tilde{\mathbf{u}}\}\cap\{\mathbf{u}\}),\,k\in\mathbb{Z}:\cdots}\!\!\!\!\!\!\!\!\!\!\!\!\big\{\Vert\mathbf{v}-\tilde{\mathbf{u}}\Vert-\Vert\mathbf{v}_{0}-\tilde{\mathbf{u}}\Vert-\Vert\mathbf{v}-\mathbf{u}\Vert+\Vert\mathbf{v}_{0}-\mathbf{u}\Vert+kL\big\}\bigg),
\end{align*}
where the ``$\cdots$'' denotes the condition ``(there exists $a,a'\in[n_{1}]$, $a\neq a'$ such that $k\in\mathcal{G}_{1,a}-\mathcal{G}_{1,a'}+b_{1}\mathbb{Z}$) or (there exists $a\in[n_{1}]$ such that $k\in\mathcal{G}_{1,a}-\mathcal{G}_{1,a}+b_{1}(\mathbb{Z}\backslash\{0\})$)'', which holds only if ($k/n_{1}\notin\mathbb{Z}$) or ($k/n_{1}\in\mathbb{Z}$ and $|k|>b_{1}-n_{1}m$). If $|k|>b_{1}-n_{1}m$, then $\Vert\mathbf{v}-\tilde{\mathbf{u}}\Vert-\Vert\mathbf{v}_{0}-\tilde{\mathbf{u}}\Vert-\Vert\mathbf{v}-\mathbf{u}\Vert+\Vert\mathbf{v}_{0}-\mathbf{u}\Vert+kL\notin[0,L]$ since $(b_{1}-n_{1}m)L>8\zeta$. Hence, we only need to consider the case $k/n_{1}\notin\mathbb{Z}$, and 
\begin{align*}
\psi_{1}(\mathbf{u}) & \ge\inf\bigg(\{L\}\cup\bigg([0,\infty)\cap\\
 & \bigcup_{\tilde{\mathbf{u}}\in\mathcal{S}_{1}\backslash\{\mathbf{u}\},\,\mathbf{v}\in\mathcal{D}_{1},\,k\in\mathbb{Z}:\,k/n_{1}\notin\mathbb{Z}}\!\!\!\!\!\!\!\!\!\!\!\!\big\{\Vert\mathbf{v}-\tilde{\mathbf{u}}\Vert-\Vert\mathbf{v}_{0}-\tilde{\mathbf{u}}\Vert-\Vert\mathbf{v}-\mathbf{u}\Vert+\Vert\mathbf{v}_{0}-\mathbf{u}\Vert+kL\big\}\bigg)\bigg)\\
 & \ge\inf\Big(\{L\}\cup\Big([0,\infty)\cap\big(\mathcal{W}+L(\mathbb{Z}\backslash n_{1}\mathbb{Z})\big)\Big)\Big).
\end{align*}
  By Dirichlet's theorem on simultaneous approximation \cite{schmidt1980diophantine}, for every $\epsilon>0$, there exists $q\in\mathbb{N}$ such that $|wq-\lceil wq\rfloor|\le\epsilon$ for all $w\in\mathcal{W}$, where $\lceil wq\rfloor$ is the closest integer to $wq$. Equivalently, $\mathcal{W}\subseteq q^{-1}(\mathbb{Z}+[-\epsilon,\epsilon])$. Take $L=1/(qn_{1})$. We have
\begin{align*}
 & \mathcal{W}+L(\mathbb{Z}\backslash n_{1}\mathbb{Z})\\
 & \subseteq\frac{1}{q}(\mathbb{Z}+[-\epsilon,\epsilon])+\frac{1}{qn_{1}}(\mathbb{Z}\backslash n_{1}\mathbb{Z})\\
 & =\frac{1}{qn_{1}}\left((\mathbb{Z}\backslash n_{1}\mathbb{Z})+n_{1}[-\epsilon,\epsilon]\right)\\
 & \subseteq\frac{1}{qn_{1}}\left((-\infty,-1+n_{1}\epsilon]\cup[1-n_{1}\epsilon,\infty)\right).
\end{align*}
Hence, $\inf([0,\infty)\cap(\mathcal{W}+L(\mathbb{Z}\backslash n_{1}\mathbb{Z})))\ge L(1-n_{1}\epsilon)$. We can achieve a rate
\begin{align*}
 & \frac{n_{1}}{Lb_{1}}C_{\mathrm{d}}\bigg(m\int_{\mathcal{S}_{1}}\psi_{1}(\mathbf{u})\rho(\mathrm{d}\mathbf{u})\bigg)\\
 & \ge\frac{n_{1}}{Lb_{1}}C_{\mathrm{d}}\bigg(\bigg(\frac{b_{1}-8\zeta L^{-1}}{n_{1}}-1\bigg)L(1-n_{1}\epsilon)\rho(\mathcal{S}_{1})\bigg)\\
 & \ge\frac{qn_{1}^{2}}{b_{1}}C_{\mathrm{d}}\bigg(\bigg(\frac{b_{1}}{qn_{1}^{2}}-\frac{10\zeta}{n_{1}}\bigg)(1-n_{1}\epsilon)\rho(\mathcal{S}_{1})\bigg)\\
 & \to\rho(\mathcal{S}_{1})/e,
\end{align*}
where we take $n_{1}=\lfloor1/\sqrt{\epsilon}\rfloor$, $b_{1}=n_{1}\lfloor q\sqrt{n_{1}}\rfloor$, and $\epsilon\to0$.
\end{IEEEproof}

\subsection{Proof of Theorem \ref{thm:enough_infinite}}\label{subsec:pf_enough_infinite}

To achieve the cut-set outer bound, it suffices to focus on the case where the source sets $\mathcal{S}_{1},\ldots,\mathcal{S}_{\ell}$ are disjoint compact sets. To prove this, consider general (possibly non-disjoint) $\mathcal{S}_{1},\ldots,\mathcal{S}_{\ell}$. Let $\{\mathcal{U}_{1},\ldots,\mathcal{U}_{L}\}$ be the partition of $\mathbb{R}^{d}$ that is the coarsest common refinement of the partitions $\{\mathcal{S}_{i},\mathbb{R}^{d}\backslash\mathcal{S}_{i}\}$ for $i\in[\ell]$, so we have $\mathcal{U}_{j}\subseteq\mathcal{S}_{i}$ or $\mathcal{U}_{j}\cap\mathcal{S}_{i}=\emptyset$ for every $j,i$. Let $\Theta_{i}:=\{j\in[L]:\,\mathcal{U}_{j}\subseteq\mathcal{S}_{i}\}$. The cut-set outer bound is the set of rate tuples $(R_{i})_{i}$ satisfying $\sum_{i\in G}R_{i}\le\sum_{j\in\bigcup_{i\in G}\Theta_{i}}\rho(\mathcal{U}_{j})/e$ for all $G\subseteq[\ell]$. One can check that the maximum weighted sum rate $\sum_{i}\lambda_{i}R_{i}$ for $\lambda_{1}\ge\cdots\ge\lambda_{\ell}\ge0$ is attained at $R_{i}=\sum_{j\in\Theta_{i}\backslash\bigcup_{i'=1}^{i-1}\Theta_{i'}}\rho(\mathcal{U}_{j})/e$, which can also be attained when the source sets are $\tilde{\mathcal{S}}_{i}:=\bigcup_{j\in\Theta_{i}\backslash\bigcup_{i'=1}^{i-1}\Theta_{i'}}\mathcal{U}_{j}$ (which are disjoint) instead of $\mathcal{S}_{i}$. The same holds for other ordering among the coefficients $\lambda_{1},\ldots,\lambda_{\ell}$. Hence, to attain any maximum weighted sum rate, it suffices to design a coding scheme for some disjoint source sets. To attain any rate tuple in the cut-set outer bound, it suffices to perform time sharing (convex combination) of coding schemes for disjoint source sets. Although these $\tilde{\mathcal{S}}_{i}$ may not be closed sets, we can turn them into closed sets with an arbitrarily small decrease of rate.\footnote{Let $\hat{\mathcal{U}}_{j}:=\mathcal{U}_{j}\backslash\bigcup_{i:j\notin\Theta_{i}}(\mathcal{S}_{i}+\epsilon\mathrm{int}\mathrm{B}^{d})$, where $\epsilon>0$, and $\mathrm{int}\mathrm{B}^{d}$ is the unit open ball, and let $\hat{\mathcal{S}}_{i}:=\bigcup_{j\in\Theta_{i}\backslash\bigcup_{i'=1}^{i-1}\Theta_{i'}}\hat{\mathcal{U}}_{j}$. Then $\hat{\mathcal{U}}_{j}$ and $\hat{\mathcal{S}}_{i}$ are closed. Note that $\mathcal{U}_{j}\backslash\hat{\mathcal{U}}_{j}$ decreases to $\emptyset$ as $\epsilon\to0$ since every $\mathbf{x}\notin\mathcal{S}_{i}$ must have a positive distance to $\mathcal{S}_{i}$ (due to compactness of $\mathcal{S}_{i}$), so $\lim_{\epsilon\to0}\rho(\mathcal{U}_{j}\backslash\hat{\mathcal{U}}_{j})=0$, and the rate penalty for considering $\hat{\mathcal{S}}_{i}$ instead of $\tilde{\mathcal{S}}_{i}$ is arbitrarily small.} Hereafter, we assume $\mathcal{S}_{1},\ldots,\mathcal{S}_{\ell}$ are disjoint compact sets, and we will design a scheme for a rate vector $(R_{i})_{i}$ in the interior of the cut-set bound region, with $R_{i}<\rho(\mathcal{S}_{i})/e$. Let the minimum distance between $\mathcal{S}_{i}$ and $\mathcal{S}_{j}$ ($i\neq j$) be $\delta_{\mathcal{S}}$. We have $\delta_{\mathcal{S}}>0$ since $\mathcal{S}_{1},\ldots,\mathcal{S}_{\ell}$ are disjoint compact sets. Let $r>0$ be such that $\mathcal{S}_{i},\mathcal{D}_{i}\subseteq r\mathrm{B}^{d}$ (the ball of radius $r$).

Fix $0<\epsilon_{3}\le\epsilon_{2}\le\epsilon\le L<\min\{1,\delta_{\mathcal{S}}\}/2$ with $\epsilon_{2}<\epsilon L/6$, and $n\in\mathbb{N}$. The coding is performed in two stages. In the first stage (the \emph{broadcast stage}), every source node use point-to-point codes for the Poisson channel to broadcast their messages. In the second stage (the \emph{localization stage}), the infinite-power points repeat the pulses they received during the broadcast stage.

\textbf{Broadcast stage} happens during time $[0,T_{\mathrm{b}}]$ where $T_{\mathrm{b}}:=n(1+\epsilon)L+2/\epsilon_{3}$. Let $\mathcal{S}:=\bigcup_{i}\mathcal{S}_{i}$. Consider $n$ time slots 
\[
\mathcal{I}_{k}:=[(k-1)(1+\epsilon)L,\,(k-1)(1+\epsilon)L+L)
\]
for $k\in[n]$. The time slots are spaced $\epsilon L$ apart from each other. Let $f_{i}:[e^{nLR_{i}}]\times[n]\to\{0,1\}$, $g_{i}:\{0,1\}^{n}\to[e^{nLR_{i}}]$ be the encoding and decoding function of a code for the discrete memoryless Z-channel with parameter $e^{-L\rho(\mathcal{S}_{i})}$ (i.e., the channel $p_{Y|X}$ from $\{0,1\}$ to $\{0,1\}$ with $p_{Y|X}(0|1)=e^{-L\rho(\mathcal{S}_{i})}$, $p_{Y|X}(0|0)=1$). Intuitively, this is possible because the capacity of the Z-channel is $L\rho(\mathcal{S}_{i})/e+o(L)$ for small $L$, so a code exists as long as $R_{i}<\rho(\mathcal{S}_{i})/e$. The precise construction of $f_{i},g_{i}$ will be given later. In the broadcast stage, during time $t\in\mathcal{I}_{k}$, node $\mathbf{u}\in\mathcal{S}_{i}$ will transmit pulses with intensity 
\[
\mu_{t}(\mathbf{u})=X_{k}:=f_{i}(M_{i},k).
\]
Assume that the $j$-th pulse emitted during the broadcast stage is from node $\mathbf{U}_{j}$ at time $T_{j}$, for $j=1,\ldots,N'$.

\textbf{Localization stage} happens during time $[T_{\mathrm{b}},\,T_{\mathrm{b}}+(\epsilon T_{\mathrm{b}}+1/\epsilon_{3})|\mathcal{E}|]$. The localization stage consists of $|\mathcal{E}|$ steps, each of duration $\epsilon T_{\mathrm{b}}+1/\epsilon_{3}$ and corresponds to one infinite-power point $\mathbf{x}\in\mathcal{E}$. Let 
\[
\mathcal{R}_{\mathbf{x}}:=\{\mathbf{w}\in\mathbb{R}^{d}:\,\angle(\mathbf{x},\mathbf{w})\le\epsilon_{2},\,\Vert\mathbf{w}\Vert\le1/(4\epsilon_{3})\}
\]
for $\mathbf{x}\in\mathcal{E}$. Since $\mathbf{x}$ is an infinite power point, we have $\lim_{\epsilon_{3}\to0}\rho(\mathcal{R}_{\mathbf{x}})=\infty$ for any fixed $\epsilon_{2}$. We assume $\rho(\mathcal{R}_{\mathbf{x}})<\infty$ for any fixed $\epsilon_{2},\epsilon_{3}$ (if $\rho(\mathcal{R}_{\mathbf{x}})=\infty$, we can consider a finite $\tilde{\rho}_{\epsilon_{3}}\le\rho$ with $\lim_{\epsilon_{3}\to0}\tilde{\rho}_{\epsilon_{3}}(\mathcal{R}_{\mathbf{x}})=\infty$ instead). 

In step $\mathbf{x}$ which starts at time $T_{\mathbf{x}}\ge T_{\mathrm{b}}$, the nodes in $\mathcal{R}_{\mathbf{x}}$ repeat their received pulses that arrived during the broadcast stage, with time shifted and scaled so that if node $\mathbf{0}\in\mathbb{R}^{d}$ emitted a pulse at time $t$ during the broadcast stage, then node $\mathbf{0}$ will receive the repeated pulses at time $\in T_{\mathbf{x}}+t\epsilon+[0,\epsilon_{2}]$ in the localization stage. To achieve this, node $\mathbf{w}\in\mathcal{R}_{\mathbf{x}}$, which observes pulses at times $\Vert\mathbf{w}-\mathbf{U}_{j}\Vert+T_{j}$ for $j=1,\ldots,N'$, transmit at full power during time $\bigcup_{j=1}^{N'}(T_{\mathbf{x}}+\tilde{\mathcal{I}}_{\mathbf{w},j})$ where
\begin{align*}
\tilde{\mathcal{I}}_{\mathbf{w},j} & :=(\Vert\mathbf{w}-\mathbf{U}_{j}\Vert+T_{j}-\Vert\mathbf{w}\Vert)\epsilon-\Vert\mathbf{w}\Vert+[0,\epsilon_{2}]\\
 & =(\mathrm{rd}(\mathbf{w},\mathbf{U}_{j})+T_{j})\epsilon-\Vert\mathbf{w}\Vert+[0,\epsilon_{2}].
\end{align*}
The pulses emitted during time $T_{\mathbf{x}}+\tilde{\mathcal{I}}_{\mathbf{w},j}$ from $\mathbf{w}\in\mathcal{R}_{\mathbf{x}}$ arrive at node $\mathbf{v}\in r\mathrm{B}^{d}$ during time 
\begin{align*}
 & T_{\mathbf{x}}+(\mathrm{rd}(\mathbf{w},\mathbf{U}_{j})+T_{j})\epsilon+\mathrm{rd}(\mathbf{w},\mathbf{v})+[0,\epsilon_{2}]\\
 & \subseteq T_{\mathbf{x}}+(\mathrm{rd}(\mathbf{x},\mathbf{U}_{j})+T_{j})\epsilon+\mathrm{rd}(\mathbf{x},\mathbf{v})+c\epsilon_{2}[-1,1],
\end{align*}
where $c>2$ is a constant (which only depends on $\mathcal{E}$ and $r$) such that for every $\mathbf{x}\in\mathcal{E}$, $\mathbf{w}\in\mathbb{R}^{d}$, $\mathbf{v}\in r\mathrm{B}^{d}$, $\angle(\mathbf{x},\mathbf{w})\le\epsilon_{2}$ implies $|\mathrm{rd}(\mathbf{x},\mathbf{v})-\mathrm{rd}(\mathbf{w},\mathbf{v})|\le(c/2-1)\epsilon_{2}$.  

\textbf{Decoding.} Fix $i\in[\ell]$ throughout the discussion on decoding. Consider receiver node $\mathbf{v}\in\mathcal{D}_{i}$. Let $Z_{\mathbf{v},k}\in\{0,1\}$ for $k\in[n]$, with $Z_{\mathbf{v},k}=1$ if and only if there exist $\mathbf{u}\in\mathcal{S}_{i}$ and $t\in\mathcal{I}_{k}$ such that for every $\mathbf{x}\in\mathcal{E}$, node $\mathbf{v}$ received at least $\epsilon_{2}\rho(\mathcal{R}_{\mathbf{x}})/2$ pulses during time 
\[
T_{\mathbf{x}}+(\mathrm{rd}(\mathbf{x},\mathbf{u})+t)\epsilon+\mathrm{rd}(\mathbf{x},\mathbf{v})+c\epsilon_{2}[-1,1]
\]
in the localization stage. Node $\mathbf{v}$ then recovers $\hat{M}_{i,\mathbf{v}}:=g_{i}((Z_{\mathbf{v},k})_{k})$.

We now analyze the error probability. Let $Y_{k}\in\{0,1\}$ for $k\in[n]$, where $Y_{k}=1$ if and only if there exists $j\in[N']$ such that $\mathbf{U}_{j}\in\mathcal{S}_{i}$ and $T_{j}\in\mathcal{I}_{k}$, i.e., there exists a node in $\mathcal{S}_{i}$ which emitted a pulse during time $\mathcal{I}_{k}$ in the broadcast stage. Note that $X_{k}=f_{i}(M_{i},k)\to Y_{k}$ is a memoryless Z-channel with parameter $e^{-L\rho(\mathcal{S}_{i})}$, i.e., $\mathbb{P}(Y_{k}=0|X_{k}=1)=e^{-L\rho(\mathcal{S}_{i})}$ and $\mathbb{P}(Y_{k}=0|X_{k}=0)=1$. Let $\tilde{Y}_{k}\in\{0,1\}$ for $k\in[n]$, where $\tilde{Y}_{k}=1$ if and only there exists $j\in[N']$ such that $\mathbf{U}_{j}\in\mathcal{S}_{i}$, $T_{j}\in\mathcal{I}_{k}$, and for every $\mathbf{x}\in\mathcal{E}$, the total number of pulses emitted by $\mathbf{w}\in\mathcal{R}_{\mathbf{x}}$ during time $T_{\mathbf{x}}+\tilde{\mathcal{I}}_{\mathbf{w},j}$ (summed over $\mathbf{w}\in\mathcal{R}_{\mathbf{x}}$) is at least $\epsilon_{2}\rho(\mathcal{R}_{\mathbf{x}})/2$. By definition, $\tilde{Y}_{k}\le\min\{Y_{k},Z_{\mathbf{v},k}\}$. Also, 
\begin{align}
 & \mathbb{P}(\tilde{Y}_{k}=1|Y_{k}=1)\nonumber \\
 & \ge\prod_{\mathbf{x}\in\mathcal{E}}\mathbb{P}\left(\mathrm{Poi}(\epsilon_{2}\rho(\mathcal{R}_{\mathbf{x}}))\ge\epsilon_{2}\rho(\mathcal{R}_{\mathbf{x}})/2\right),\label{eq:pf_Ytilde_Y}
\end{align}
where we write $\mathbb{P}(\mathrm{Poi}(\alpha)\ge t)=\mathbb{P}(Z\ge t)$ where $Z\sim\mathrm{Poi}(\alpha)$. This probability approaches $1$ as $\epsilon_{2}\min_{\mathbf{x}\in\mathcal{E}}\rho(\mathcal{R}_{\mathbf{x}})\to\infty$. This gives a lower bound on $\mathbb{P}(Z_{\mathbf{v},k}=1|Y_{k}=1)$.

We now upper-bound $\mathbb{P}(Z_{\mathbf{v},k}=1|Y_{k}=0)$. Let $\bar{Y}_{k}\in\{0,1\}$ for $k\in[n]$, with $\bar{Y}_{k}=1$ if and only if there exist $\mathbf{u}\in\mathcal{S}_{i}$ and $t\in\mathcal{I}_{k}$ such that for every $\mathbf{x}\in\mathcal{E}$, the total number of pulses emitted by $\mathbf{w}\in\mathcal{R}_{\mathbf{x}}$ during time 
\[
T_{\mathbf{x}}+(\mathrm{rd}(\mathbf{w},\mathbf{u})+t)\epsilon-\Vert\mathbf{w}\Vert+2c\epsilon_{2}[-1,1]
\]
 (summed over $\mathbf{w}\in\mathcal{R}_{\mathbf{x}}$) is at least $\epsilon_{2}\rho(\mathcal{R}_{\mathbf{x}})/2$. By definition, $\bar{Y}_{k}\ge Z_{\mathbf{v},k}$.

We condition on the event $Y_{k}=0$, so the nodes in $\mathcal{S}_{i}$ did not emit pulses during $\mathcal{I}_{k}$, and hence they did not emit pulses during $\mathcal{I}_{k}+\epsilon L[-1,1]$ since the time slots are spaced $\epsilon L$ apart from each other.  If $\bar{Y}_{k}=1$, then by the construction of the scheme, there exist $\mathbf{u}\in\mathcal{S}_{i}$ and $t\in\mathcal{I}_{k}$ such that for every $\mathbf{x}\in\mathcal{E}$, there exists $j_{\mathbf{x}}\in[N']$ and $\mathbf{w}\in\mathcal{R}_{\mathbf{x}}$ such that
\[
\big|\mathrm{rd}(\mathbf{w},\mathbf{U}_{j_{\mathbf{x}}})+T_{j_{\mathbf{x}}}-\mathrm{rd}(\mathbf{w},\mathbf{u})-t\big|\le3c\epsilon_{2}/\epsilon,
\]
and hence
\begin{equation}
\big|\mathrm{rd}(\mathbf{x},\mathbf{U}_{j_{\mathbf{x}}})+T_{j_{\mathbf{x}}}-\mathrm{rd}(\mathbf{x},\mathbf{u})-t\big|\le4c\epsilon_{2}/\epsilon.\label{eq:pf_rd_approx}
\end{equation}
Consider $\mathcal{E}'\subseteq\mathcal{E}$ where the function $\mathcal{S}_{i}\times[0,L]\to\mathbb{R}^{\mathcal{E}'}$, $(\mathbf{u},t)\mapsto(\mathrm{rd}(\mathbf{x},\mathbf{u})+t)_{\mathbf{x}\in\mathcal{E}'}$ is injective. Let the set of such $\mathcal{E}'$ be $\mathcal{F}\subseteq2^{\mathcal{E}}$. For $\mathcal{E}'\in\mathcal{F}$, consider the range $\mathrm{Ran}(\mathcal{E}')\subseteq\mathbb{R}^{\mathcal{E}'}$ of the aforementioned injective function (which is compact since $\mathcal{S}_{i}\times[0,L]$ is compact). Since the function restricted to $\mathcal{S}_{i}\times[0,L]\to\mathrm{Ran}(\mathcal{E}')$ is a homeomorphism, the inverse function $\psi_{\mathcal{E}'}:\mathrm{Ran}(\mathcal{E}')\to\mathcal{S}_{i}\times[0,L]$ is continuous, and hence uniformly continuous by the Heine-Cantor theorem. There exists a non-decreasing function $\kappa:\mathbb{R}_{\ge0}\to\mathbb{R}_{\ge0}$ with $\kappa(\tau)>0$ for $\tau>0$, such that for every $\mathcal{E}'\in\mathcal{F}$, $\mathbf{u}_{1},\mathbf{u}_{2}\in\mathcal{S}_{i}$ and $t_{1},t_{2}\in[0,L]$ (also holds for $t_{1},t_{2}\in\mathcal{I}_{k}$ by shifting), we have
\begin{align}
 & \kappa(\Vert\mathbf{u}_{2}-\mathbf{u}_{1}\Vert+|t_{2}-t_{1}|)\nonumber \\
 & \le\max_{\mathbf{x}\in\mathcal{E}'}|\mathrm{rd}(\mathbf{x},\mathbf{u}_{2})+t_{2}-\mathrm{rd}(\mathbf{x},\mathbf{u}_{1})-t_{1}|.\label{eq:pf_coLipschitz}
\end{align}
Assume $\kappa(\tau)\le\tau$ without loss of generality. Let $\kappa^{-1}(\zeta):=\sup\{\tau\ge0:\kappa(\tau)\le\zeta\}$. We have $\kappa^{-1}(\zeta)\ge\zeta$ and $\lim_{\zeta\to0}\kappa^{-1}(\zeta)=0$.

If the $j_{\mathbf{x}}$'s are the same across $\mathbf{x}$, then $\kappa(\Vert\mathbf{U}_{j_{\mathbf{x}}}-\mathbf{u}\Vert+|T_{j_{\mathbf{x}}}-t|)\le4c\epsilon_{2}/\epsilon$, which is impossible as long as $4c\epsilon_{2}/\epsilon<\kappa(\epsilon L)$, since $Y_{k}=0$ implies $\mathbf{U}_{j_{\mathbf{x}}}\notin\mathcal{S}_{i}$ or $T_{j_{\mathbf{x}}}\notin\mathcal{I}_{k}+\epsilon L[-1,1]$, so $\Vert\mathbf{U}_{j_{\mathbf{x}}}-\mathbf{u}\Vert+|T_{j_{\mathbf{x}}}-t|\ge\epsilon L$ (recall that $\epsilon L<\delta_{\mathcal{S}}$). Hence, assuming $\epsilon_{2}<\epsilon\kappa(\epsilon L)/(4c)$,  the $j_{\mathbf{x}}$'s cannot be all the same. Partition $\mathcal{E}$ into nonempty $\mathcal{E}_{1},\mathcal{E}_{2}$ where there are no $\mathbf{x}_{1}\in\mathcal{E}_{1}$, $\mathbf{x}_{2}\in\mathcal{E}_{2}$ with $j_{\mathbf{x}_{1}}=j_{\mathbf{x}_{2}}$ (we call this a \emph{valid partition}). By the assumption of the theorem, at least one of $\mathcal{E}_{1},\mathcal{E}_{2}$ is in $\mathcal{F}$. Assume it is $\mathcal{E}'\in\mathcal{F}$.  For a fixed $\mathcal{E}'\in\mathcal{F}$, we will upper-bound the probability of this \emph{considered event}: ``there exists $\mathbf{u},t,(j_{\mathbf{x}})_{\mathbf{x}\in\mathcal{E}}$ such that (\ref{eq:pf_rd_approx}) holds for all $\mathbf{x}\in\mathcal{E}$, and $\mathcal{E}',\mathcal{E}\backslash\mathcal{E}'$ is a valid partition''. Let $\mathcal{G}_{\mathcal{E}'}\subseteq\mathcal{S}_{i}\times\mathcal{I}_{k}$ be the set of $(\mathbf{u},t)$ that satisfies (\ref{eq:pf_rd_approx}) for all $\mathbf{x}\in\mathcal{E}'$. For every $(\mathbf{u}_{1},t_{1}),(\mathbf{u}_{2},t_{2})\in\mathcal{G}_{\mathcal{E}'}$, by (\ref{eq:pf_coLipschitz}), we have $\Vert\mathbf{u}_{2}-\mathbf{u}_{1}\Vert+|t_{2}-t_{1}|\le\kappa^{-1}(8c\epsilon_{2}/\epsilon)$. Hence, there exists $\bar{\mathbf{u}},\bar{t}$ (which are functions of $(\mathbf{U}_{j_{\mathbf{x}}},T_{j_{\mathbf{x}}})_{\mathbf{x}\in\mathcal{E}'}$) such that every $(\mathbf{u},t)\in\mathcal{G}_{\mathcal{E}'}$ satisfies $\Vert\mathbf{u}-\bar{\mathbf{u}}\Vert+|t-\bar{t}|\le\kappa^{-1}(8c\epsilon_{2}/\epsilon)$. For $\tilde{\mathbf{x}}\in\mathcal{E}\backslash\mathcal{E}'$, by (\ref{eq:pf_rd_approx}) and $(\mathbf{u},t)\in\mathcal{G}_{\mathcal{E}'}$, we have
\begin{align}
\big|\mathrm{rd}(\mathbf{x},\mathbf{U}_{j_{\tilde{\mathbf{x}}}})+T_{j_{\tilde{\mathbf{x}}}}-\mathrm{rd}(\mathbf{x},\bar{\mathbf{u}})-\bar{t}\big| & \le4c\epsilon_{2}/\epsilon+\kappa^{-1}(8c\epsilon_{2}/\epsilon)\nonumber \\
 & \le2\kappa^{-1}(8c\epsilon_{2}/\epsilon).\label{eq:pf_ubar}
\end{align}
To upper-bound the probability of the considered event, we consider the worst-case pulse process where every node in $\mathcal{S}:=\bigcup_{i'\in[\ell]}\mathcal{S}_{i'}$ attempted to emit pulses during time $[0,n(1+\epsilon)L]$ in the broadcast stage, i.e., $(\mathbf{U}_{j},T_{j})_{j\in[N']}$ is a Poisson point process with intensity measure $\rho|_{\mathcal{S}}\times\lambda|_{[0,n(1+\epsilon)L]}$. This intensity measure is pointwise greater than the intensity measure used by the coding scheme, and hence gives more pulses, and a higher probability of the considered event. Note that (\ref{eq:pf_rd_approx}) implies 
\begin{align*}
\big|T_{j_{\mathbf{x}}}-k(1+\epsilon)L\big| & \le2r+(1+\epsilon)L+4c\epsilon_{2}/\epsilon\\
 & \le2r+4c+2\,=:\,c'/2.
\end{align*}
Hence, we only need to consider pulses with time $\bar{\mathcal{I}}_{k}:=k(1+\epsilon)L+(c'/2)[-1,1]$. For the sake of bounding the probability of the event, we can assume $(\mathbf{U}_{j},T_{j})_{j\in[N']}$ is a Poisson point process with intensity measure $\rho|_{\mathcal{S}}\times\lambda|_{\bar{\mathcal{I}}_{k}}$. We have $N'\sim\mathrm{Poi}(c'\rho(\mathcal{S}))$. Assume the points $(\mathbf{U}_{j},T_{j})_{j}$ are randomly shuffled so that $(\mathbf{U}_{j},T_{j})_{j\in[N']}$ are i.i.d. conditional on $N'$. Conditional on $N'$, there are at most $(N')^{|\mathcal{E}'|}$ ways of choosing $(j_{\mathbf{x}})_{\mathbf{x}\in\mathcal{E}'}$, where each way will give a pair $(\bar{\mathbf{u}},\bar{t})$ which depends only on $(\mathbf{U}_{j_{\mathbf{x}}},T_{j_{\mathbf{x}}})_{\mathbf{x}\in\mathcal{E}'}$. For $\tilde{\mathbf{x}}\in\mathcal{E}\backslash\mathcal{E}'$, for any fixed $j_{\tilde{\mathbf{x}}}$, since $T_{j_{\tilde{\mathbf{x}}}}\sim\mathrm{Unif}(\bar{\mathcal{I}}_{k})$ is independent of $\mathbf{U}_{j_{\tilde{\mathbf{x}}}}$ and $(\mathbf{U}_{j_{\mathbf{x}}},T_{j_{\mathbf{x}}})_{\mathbf{x}\in\mathcal{E}'}$ (and hence $\bar{\mathbf{u}},\bar{t}$), the probability that (\ref{eq:pf_ubar}) holds is at most $2\kappa^{-1}(8c\epsilon_{2}/\epsilon)/c'$. By union bound over $(j_{\mathbf{x}})_{\mathbf{x}\in\mathcal{E}'}$ and $j_{\tilde{\mathbf{x}}}$, the probability of the considered event conditional on $N'$ is at most $(N')^{|\mathcal{E}'|+1}\cdot2\kappa^{-1}(8c\epsilon_{2}/\epsilon)/c'$. Hence, the probability of the considered event is at most 
\begin{align*}
 & \frac{2}{c'}\kappa^{-1}(8c\epsilon_{2}/\epsilon)\mathbb{E}[(N')^{|\mathcal{E}|}]\\
 & \le\frac{2}{c'}\kappa^{-1}(8c\epsilon_{2}/\epsilon)\mathbb{E}[e^{|\mathcal{E}|N'}]\\
 & =\frac{2}{c'}\kappa^{-1}(8c\epsilon_{2}/\epsilon)\exp\big(c'\rho(\mathcal{S})(e^{|\mathcal{E}|}-1)\big).
\end{align*}
Taking union bound over $\mathcal{E}'\subseteq\mathcal{E}$, we have
\begin{align*}
 & \mathbb{P}(\bar{Y}_{k}=1|Y_{k}=0)\\
 & \le\frac{2^{|\mathcal{E}|+1}}{c'}\kappa^{-1}(8c\epsilon_{2}/\epsilon)\exp\big(c'\rho(\mathcal{S})(e^{|\mathcal{E}|}-1)\big).
\end{align*}
Since $\lim_{\zeta\to0}\kappa^{-1}(\zeta)=0$, for every $\epsilon$, there exists $\epsilon_{2}$ such that $\mathbb{P}(\bar{Y}_{k}=1|Y_{k}=0)\le\epsilon^{2}/16$. By (\ref{eq:pf_Ytilde_Y}), there exists $\epsilon_{3}$ such that $\epsilon_{2}\min_{\mathbf{x}\in\mathcal{E}}\rho(\mathcal{R}_{\mathbf{x}})$ is large enough that $\mathbb{P}(\tilde{Y}_{k}=0|Y_{k}=1)\le\epsilon^{2}/16$. Recall that $\tilde{Y}_{k}\le Z_{\mathbf{v},k}\le\bar{Y}_{k}$. If $[\tilde{Y}_{k},\bar{Y}_{k}]\subseteq\{Y_{k}\}$, then $Z_{\mathbf{v},k}=Y_{k}$. We have
\begin{align*}
 & \mathbb{E}\left[\left|\left\{ k\in[n]:\,[\tilde{Y}_{k},\bar{Y}_{k}]\nsubseteq\{Y_{k}\}\right\} \right|\right]\\
 & \le\mathbb{E}\left[\left|\left\{ k\in[n]:\,\tilde{Y}_{k}<Y_{k}\;\mathrm{or}\;\bar{Y}_{k}>Y_{k}\right\} \right|\right]\\
 & \le\sum_{k=1}^{n}\mathbb{P}\left((Y_{k},\tilde{Y}_{k})=(1,0)\;\mathrm{or}\;(Y_{k},\bar{Y}_{k})=(0,1)\right)\le\frac{n\epsilon^{2}}{8}.
\end{align*}
By Markov's inequality, with probability $\ge1-\epsilon/4$, we have $|\{k:\,[\tilde{Y}_{k},\bar{Y}_{k}]\nsubseteq\{Y_{k}\}\}|\le n\epsilon/2$, and hence $\max_{\mathbf{v}\in\mathcal{D}_{i}}\Vert Z_{\mathbf{v}}^{n}-Y^{n}\Vert_{1}\le n\epsilon/2$ (write $Z_{\mathbf{v}}^{n}=(Z_{\mathbf{v},k})_{k}\in\{0,1\}^{n}$). 

We now construct the code $f_{i},g_{i}$. Recall that $X_{k}=f_{i}(M_{i},k)\to Y_{k}$ is a memoryless Z-channel with parameter $e^{-L\rho(\mathcal{S}_{i})}$, and we have $[\tilde{Y}_{k},\bar{Y}_{k}]\subseteq\{Y_{k}\}$ for most $k$ which implies $Z_{\mathbf{v},k}=Y_{k}$. Hence, we should design a robust code for the Z-channel. Given a probability mass function $p_{X}$ over a finite set $\mathcal{X}$, define the $\epsilon$\emph{-typical set} to be
\[
\mathcal{T}_{\epsilon}^{n}(p_{X}):=\left\{ x^{n}\in\mathcal{X}^{n}:\,\Vert\hat{p}_{x^{n}}-p_{X}\Vert_{\mathrm{TV}}\le\epsilon\right\} ,
\]
where $\hat{p}_{x^{n}}$ is the empirical distribution of $x^{n}$, and $\Vert q-p\Vert_{\mathrm{TV}}=(1/2)\sum_{x\in\mathcal{X}}|q(x)-p(x)|$ is the total variation distance. This definition is different from the usual one, in the sense that $p_{X}(x)=0$ does not imply $\hat{p}_{x^{n}}(x)=0$. By law of large numbers, $\lim_{n\to\infty}\mathbb{P}_{X^{n}\sim p_{X}^{n}}(X^{n}\in\mathcal{T}_{\epsilon}^{n}(p_{X}))=1$. By Sanov's theorem \cite{cover2006elements}, for distributions $p_{X},q_{X}$, we have
\begin{align}
 & \mathbb{P}_{X^{n}\sim q_{X}^{n}}(X^{n}\in\mathcal{T}_{\epsilon}^{n}(p_{X}))\nonumber \\
 & \le\exp\Big(-n\inf_{p^{*}:\,\Vert p^{*}-p_{X}\Vert_{\mathrm{TV}}\le\epsilon}D(p^{*}\Vert q_{X})+|\mathcal{X}|\log(n+1)\Big).\label{eq:sanov}
\end{align}

To construct the code, we use a variant of the standard strategy for proving the channel coding theorem \cite{cover2006elements}. Generate the i.i.d. codebook $f_{i}(m,k)\stackrel{\mathrm{iid}}{\sim}p_{X}$ for $m\in[e^{nLR_{i}}]$ and $k\in[n]$, where $p_{X}$ is the optimal input distribution for the Z-channel with parameter $e^{-L\rho(\mathcal{S}_{i})}$. Consider $p_{X,Y}=p_{X}p_{Y|X}$ where $p_{Y|X}$ is the Z-channel (i.e., $p_{Y|X}(0|1)=e^{-L\rho(\mathcal{S}_{i})}$ and $p_{Y|X}(0|0)=1$), and let its $Y$-marginal be $p_{Y}$. For the decoding function, $g_{i}(z^{n})$ is the unique $m$ such that $(f_{i}(m),z^{n})\in\mathcal{T}_{\epsilon}^{n}(p_{X,Y})$ where $f_{i}(m):=(f_{i}(m,k))_{k}$ (if there is no unique $m$, output an arbitrary value). 

We now analyze the error probability. Assume $M_{i}=1$ is sent, $X^{n}=f_{i}(1)$, and $Y^{n}|X^{n}\sim p_{Y|X}^{n}$. The probability that $(X^{n},Y^{n})\notin\mathcal{T}_{\epsilon/2}^{n}(p_{X,Y})$ approaches $0$ by law of large numbers. Recall that with probability $\ge1-\epsilon/4$, $\max_{\mathbf{v}\in\mathcal{D}_{i}}\Vert Z_{\mathbf{v}}^{n}-Y^{n}\Vert_{1}\le n\epsilon/2$, and hence $(X^{n},Y^{n})\in\mathcal{T}_{\epsilon/2}^{n}(p_{X,Y})$ implies $(X^{n},Z_{\mathbf{v}}^{n})\in\mathcal{T}_{\epsilon}^{n}(p_{X,Y})$ for all $\mathbf{v}\in\mathcal{D}_{i}$. Therefore, for large enough $n$, with probability $\ge1-\epsilon/2$, we have $(X^{n},Z_{\mathbf{v}}^{n})\in\mathcal{T}_{\epsilon}^{n}(p_{X,Y})$ for all $\mathbf{v}\in\mathcal{D}_{i}$. 

By (\ref{eq:sanov}) and union bound, the probability that there exists $m\neq1$ with $(f_{i}(m),Y^{n})\in\mathcal{T}_{2\epsilon}^{n}(p_{X,Y})$ is at most
\[
e^{nLR_{i}}\exp\Big(-n\inf_{p^{*}:\,\Vert p^{*}-p_{X,Y}\Vert_{\mathrm{TV}}\le2\epsilon}D(p^{*}\Vert p_{X}p_{Y})+4\log(n+1)\Big).
\]
Taking $n\to\infty$, the error probability approaches $0$ as long as $LR_{i}<D_{2\epsilon}^{*}:=\inf_{p^{*}:\,\Vert p^{*}-p_{X,Y}\Vert_{\mathrm{TV}}\le2\epsilon}D(p^{*}\Vert p_{X}p_{Y})$. If $(f_{i}(m),Y^{n})\notin\mathcal{T}_{2\epsilon}^{n}(p_{X,Y})$ and $\max_{\mathbf{v}\in\mathcal{D}_{i}}\Vert Z_{\mathbf{v}}^{n}-Y^{n}\Vert_{1}\le n\epsilon/2$, then $(f_{i}(m),Z_{\mathbf{v}}^{n})\notin\mathcal{T}_{\epsilon}^{n}(p_{X,Y})$ for every $\mathbf{v}\in\mathcal{D}_{i}$. Hence, as long as $R_{i}<D_{2\epsilon}^{*}/L$ and $n$ is large enough, with probability $\ge1-\epsilon/2$, we have $(f_{i}(m),Z_{\mathbf{v}}^{n})\notin\mathcal{T}_{\epsilon}^{n}(p_{X,Y})$ for every $m\neq1$ and $\mathbf{v}\in\mathcal{D}_{i}$. As a result, as long as $R_{i}<D_{2\epsilon}^{*}/L$ and $n$ is large enough, with probability $\ge1-\epsilon$, we have $g_{i}(Z_{\mathbf{v}}^{n})=M_{i}$ for every $\mathbf{v}\in\mathcal{D}_{i}$. Note that $\lim_{\epsilon\to0}D_{2\epsilon}^{*}/L=I(X;Y)/L$, and $\lim_{L\to0}I(X;Y)/L=\rho(\mathcal{S}_{i})/e$. Hence, as long as $R_{i}<\rho(\mathcal{S}_{i})/e$, we can find arbitrarily small $\epsilon,L$ such that with probability $\ge1-\epsilon$, we have $g_{i}(Z_{\mathbf{v}}^{n})=M_{i}$ for every $\mathbf{v}\in\mathcal{D}_{i}$.

To conclude, we have constructed a scheme for the PPN which takes $(n(1+\epsilon)L+2/\epsilon_{3})(1+\epsilon|\mathcal{E}|)+|\mathcal{E}|/\epsilon_{3}$ unit time, with a rate $R_{i}/((1+\epsilon)(1+\epsilon|\mathcal{E}|))$ as $n\to\infty$, which is arbitrarily close to $R_{i}$ for small $\epsilon$, proving the theorem. 

\smallskip{}

\bibliographystyle{IEEEtran}
\bibliography{ref}

\end{document}